\documentclass[sigconf,screen]{acmart}

\usepackage[utf8]{inputenc}
\usepackage{subcaption}
\usepackage{mathtools} 
\usepackage{fancyvrb}
\usepackage{listings}
\usepackage{enumitem}
\usepackage{textcomp}
\usepackage{makecell}
\usepackage{tabularx}

\usepackage[toc,page]{appendix}

\usepackage{amssymb}

\AtBeginDocument{%
  }

\copyrightyear{2027} 
\acmYear{2027} 
\setcopyright{acmlicensed}\acmConference[CHI '27]{Proceedings of the CHI Conference on Human Factors in Computing Systems}{May 10--May 14, 2027}{Pittsburgh, USA}
\acmBooktitle{Proceedings of the CHI Conference on Human Factors in Computing Systems (CHI '27), May 10--May 14, 2027, Pittsburgh, USA}
\acmDOI{}
\acmISBN{}

\begin{document}


\title[Contextual Feedback]{Context Cards: Understanding How Artists Use Materialized Context to Steer AI Feedback and Reassess Their Creative Intentions}



\author{Wen-Fan Wang}
\authornote{Both authors contributed equally as first author.} 
\email{ww579@cornell.edu}
\orcid{0009-0001-1050-1170}
\affiliation{%
  \institution{Cornell Tech}
  \city{New York}
  \country{United States}
}

\author{An-Ru Cheng}
\authornotemark[1] 
\email{r14725059@cmlab.csie.ntu.edu.tw}
\orcid{0009-0005-6491-9969}
\affiliation{%
  \institution{National Taiwan University}
  \city{Taipei}
  \country{Taiwan}
}

\author{Shm Garanganao Almeda}
\email{shm.almeda@berkeley.edu}
\orcid{https://orcid.org/0000-0001-7660-313X}
\affiliation{%
  \institution{University of California, Berkeley}
  \city{California}
  \country{United States}
}

\author{TsaiHsuan Lin}
\email{r13725039@cmlab.csie.ntu.edu.tw}
\orcid{0009-0001-7153-8081}
\affiliation{%
  \institution{National Taiwan University}
  \city{Taipei}
  \country{Taiwan}
}

\author{Chi-Lan Yang}
\email{chilanyang@slis.tsukuba.ac.jp}
\orcid{0000-0003-0603-2807}
\affiliation{%
  \institution{University of Tsukuba}
  \city{Ibaraki}
  \country{Japan}
}

\author{Bing-Yu Chen}
\email{robin@ntu.edu.tw}
\orcid{0000-0003-0169-7682}
\affiliation{%
  \institution{National Taiwan University}
  \city{Taipei}
  \country{Taiwan}
  }

\renewcommand{\shortauthors}{Wang Cheng Shm Lin Yang Chen}

\ccsdesc[500]{Human-centered computing~Interactive systems and tools}
\ccsdesc[500]{Human-centered computing~User centered design}

\begin{abstract}
Feedback helps artists gain insight and refine their work. Artists rarely seek feedback without \emph{contextual information (context)}. They provide information about their artwork and desired perspectives to shape how others understand the work.
As artists turn to MLLMs for feedback, they must explicitly communicate context that human peers may already know. While prior work has explored how context can configure AI feedback, less is known about how artists revise this contextual basis as their work evolves and how these interactions shape their creative thinking.
We conducted a two-week deployment with 11 professional illustrators and concept artists using a baseline AI feedback interface in Week 1 and Context Cards, a prototype that materializes context as explicit, editable, and versioned information, in Week 2.
Tracing context configurations, feedback, and artists' actions alongside interviews and diaries, we found that artists actively configured context around what they valued and used that context outward to steer or bound AI feedback. Artists corrected the AI in both weeks, but Context Cards allowed them to examine how their intentions were reflected in feedback and carry revised understandings into subsequent interactions. Materialized context served as both a configurable basis for AI feedback and a reflective resource. We discuss design implications for representing evolving intentions, tracing their development, and supporting closure.
\end{abstract}


\keywords{Creativity \& Creative Practice, Co-Creativity \& Creative AI, Visual Art \& Image Making, Field Study, Human-Centered AI, Creativity Support Tool}
\begin{teaserfigure}
  \includegraphics[width=\textwidth]{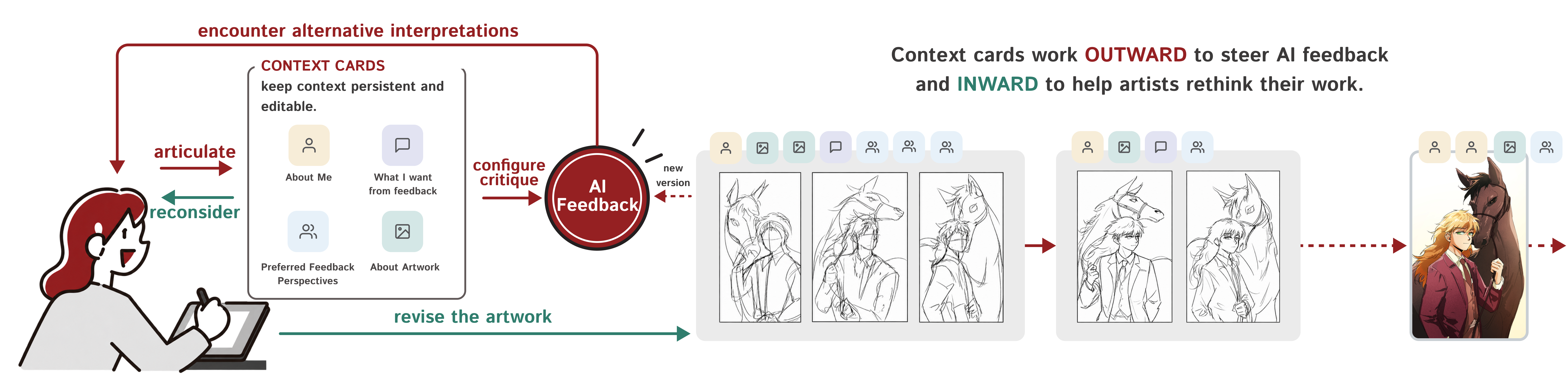}
  \caption{We examine how artists iteratively adjust the contextual information that frames AI feedback on their work, including information about themselves, their artwork, the feedback they want, and the perspective it should come from. Context cards work \textit{outward} to steer AI feedback and \textit{inward} to help artists rethink their work, forming a loop in which artists articulate context, receive feedback, revise the artwork, and update the cards across the ongoing creative process.}
  \Description{The figure illustrates an iterative loop between an artist, contextual information, and AI feedback. On the left, an artist drawing on a tablet articulates four types of contextual information as context cards: About Me, What I Want from Feedback, Preferred Feedback Perspectives, and About Artwork. An outward arrow labeled ``configure critique'' leads from the cards to an AI Feedback node. Arrows labeled ``encounter alternative interpretations'' and ``reconsider'' return from the feedback and the cards to the artist, showing the cards' inward role. An arrow labeled ``revise the artwork'' points right, where three stages of an artwork progress from rough sketches of a man and a horse to a colored illustration, with each new version sent back for AI feedback. Icons above each stage show the context cards in use, with different selections across stages, illustrating how artists adjust their context as they modify their work.}
  \label{fig:hero image}
\end{teaserfigure}


\maketitle

\section{Introduction}
\label{sec:introduction}

Seeking feedback is common across many forms of artistic practice~\cite{harrison2015inductive}. Digital illustrators and concept artists (hereafter referred to as artists), continually seek feedback throughout their creative process~\cite{harrison2015inductive, krishnakumaran2021ready}. They turn to clients, peers, and audiences to gain new insights into their work, uncover perspectives they may have overlooked, and refine the piece~\cite{wang2026aer,chung2022association,johnston2026codesigning, krishnakumaran2021ready}. Artists reflect on what they receive, iterate on their work, and seek feedback again in a cycle familiar to most creative practice~\cite{yen2017listen,crain2017share,harrison2015inductive}. 

When artists seek feedback, they rarely present their work ex situ. Feedback requests commonly accompany the work with contextual information~\cite{cheng2020critique}. We use the term \textit{``context''} broadly to cover information about the artist, their work, and the perspective from which feedback is given~\cite{cheng2020critique,darda2023impact,park2015reappraising}. 
An artist may use the question they want addressed as context, such as whether their image tells a compelling story, or whether its composition reads clearly. \textit{Context} matters because it shapes how viewers perceive and evaluate the work and what feedback they provide~\cite{darda2023impact, cheng2020critique}.
 
Artists increasingly seek feedback from Multimodal Large Language Models (MLLMs) when human feedback is unavailable, and prior work has shown that such models can be useful. Persona-based systems assemble several viewpoints at once to broaden the range of perspectives an artist encounters~\cite{chen2026critiquecrew,shin2025postermate, long2025feedquac}, and AI critique can prompt deeper design reasoning and reflection~\cite{ahn2026answer,ko2026criticmate,duan2024generating}. 


While feedback from others can draw on what they already know about the artist and their work, artists often need to communicate context explicitly to MLLM-based systems to obtain relevant feedback. Prior AI feedback systems have explored how such context can configure and personalize critique~\cite{rajabli2026artly, johnston2026codesigning, benharrak2024writer}. While some systems allow creators to revise feedback perspectives \cite{benharrak2024writer} or articulate creative intentions \cite{wang2026designerlyloop}, less attention has been paid to how artists' evolving intentions, concerns, and creative decisions become part of the revisable basis of AI feedback. Furthermore, artists' intentions, concerns, and feedback needs are not necessarily settled at the outset; they develop through repeated cycles of making and reflection~\cite{harrison2015inductive, schon2017reflective}. Articulating one's goals, whether for human feedback or for an AI system, can itself prompt creators to reconsider their goals~\cite{kim2017mosaic, tankelevitch2024metacognitive}. 
Yet little is known about how these reflective processes unfold as artists iteratively configure the contextual basis of AI feedback, engage with the resulting critique, and carry revised understandings into subsequent interactions throughout the creative process.



To address this gap, we investigate how artists progressively set up and revise the contextual information that grounds AI feedback as their work evolves. We ask:
\begin{itemize}
    \item[RQ1] How do artists construct and revise materialized context to steer AI feedback across an ongoing creative process, and how do these revisions influence the feedback they receive?
    \item[RQ2] How do artists use materialized context to articulate and reassess their intentions for the artwork as they receive AI feedback?
\end{itemize}



To explore these questions, we use \textit{Context Cards} as a research instrument. In conventional chat-based feedback interfaces, contextual information is distributed across conversation turns, making it difficult to isolate and trace the contextual basis of successive feedback responses. Context Cards materialize this context as explicit, editable, and versioned information, allowing us to trace how artists configure and revise it as they engage with feedback and reflect on their work. Our goal is not to evaluate whether Context Cards produce better feedback, but to make this otherwise implicit process observable. Following prior field deployments of creativity-support systems~\cite{liu2026artkrit}, we conducted a two-week deployment with 11 professional illustrators and concept artists working on their own ongoing projects, who used a baseline AI feedback interface in Week 1 and an interface with Context Cards in Week 2. During Week 2, participants created 214 context-card sets and received 317 structured feedback responses across 42 artworks, ranging from early sketches to finished pieces.

We found that participants adjusted contextual information to the creative stage, and revised it to direct and bound AI feedback. Although Context Cards were designed to configure feedback, participants also used them to articulate, organize, and reconsider their own creative intentions. Articulation alone, however, was not what distinguished the two conditions. Participants stated their intentions during onboarding and corrected AI interpretations in conversation in both weeks. What materialized context (\textit{Context Cards}) additionally afforded was a way for participants to inspect the AI's interpretation of their intentions, examine how those intentions were reflected in critique, and incorporate corrections into the basis of subsequent feedback. 
These interactions also revealed tensions: AI-suggested cards shaped how participants articulated their intentions, while the continuous availability of feedback drew some participants into cycles of endless revision.

In summary, our research makes the following contributions:
\begin{enumerate}
    \item An empirical account, from a two-week field deployment with 11 professional illustrators and concept artists, of the dual role of materialized context as both a configurable basis for AI feedback and a reflective resource. By tracing context configurations, generated feedback, and subsequent artist actions, we characterize how artists configure feedback and reconsider their evolving intentions, priorities, and creative decisions.
    \item Design implications for AI feedback tools to support evolving creative intentions through persistent and revisable contextual information, help artists negotiate the evaluative basis of critique, trace the development of their intentions, and balance continued reflection with creative closure.
\end{enumerate}


\section{Background \& Related Work}


\subsection{Contextualizing Feedback in Creative Practice}

Beyond identifying technical deficiencies and refining work in progress~\cite{guo2023creators,xu2014voyant,krishnakumaran2021ready}, feedback supports reflective practice~\cite{schon2017reflective} by exposing discrepancies between artists' intentions and how their work is perceived~\cite{guo2023creators,marlow2014rookie,kotturi2019wild}. Seeking feedback from broader audiences can help artists test the legibility of their ideas~\cite{xu2014voyant}, uncover stylistic directions~\cite{chung2022association}, and explore alternative approaches or interpretations~\cite{xu2014voyant,krishnakumaran2021ready}.

However, feedback does not occur around an artwork in isolation.
Danto~\cite{danto1964artworld} and Baxandall~\cite{baxandall1972painting} note that the meaning and interpretation of artworks are shaped by the historical, theoretical, social, and cultural contexts in which they are produced and received. For digital artists, context may encompass the world a piece inhabits, their creative aspirations, or current concerns~\cite{cheng2020critique,wang2026aer}. Artists selectively communicate such information to frame how others understand and respond to their work.

The information that frames feedback plays two complementary roles. One concerns the artist and the work itself, encompassing creative intentions, design rationales, uncertainties, and alternative versions ~\cite{cheng2020critique,guo2023creators,crain2017share}, as well as their own experience or career stage~\cite{kou2018beginner}.
The other looks outside-in, considering how the work is perceived by others. Creative practice involves artwork distribution and reception~\cite{almeda2025ecosystems,becker2008artworlds}, through dialogue among creators, audiences, and other stakeholders~\cite{qadri2024dialogue}. Artists consider their intended audience and how the work should read from its perspective~\cite{gao2019communication}.
In this paper, we distinguish \emph{internal context}---information about the artist, artwork, and creative process---from \emph{external context}---the evaluative perspective from which feedback is sought.


Contextual framing also involves selective disclosure. What is deliberately withheld is itself a form of context: choosing to leave viewers without certain information is a choice about how the work should be read~\cite{gaver2003ambiguity,eco1989openwork}.
This framing is consistent with contextualist accounts of art, which understand artworks as in relation to the intentions and circumstances surrounding their production and reception \cite{levinson2007contextualism}.

Contextual information can shape viewers' perception, emotional engagement, and aesthetic evaluation~\cite{darda2023impact}, as well as the quantity, actionability, and justification of feedback~\cite{cheng2020critique}. Feedback may in turn affirm, challenge, or complicate that framing, as creative intentions develop through cycles of making and reflection~\cite{schon2017reflective}.
Mosaic~\cite{kim2017mosaic} illustrates how articulating goals and design rationales alongside works-in-progress supports both feedback and reflection. Communicating intentions to generative AI can similarly prompt creators to examine them~\cite{tankelevitch2024metacognitive}, while DesignerlyLoop~\cite{wang2026designerlyloop} supports iterative intent formation through curating LLM-generated reasoning. Artists have similarly used generative systems to interrogate their creative processes~\cite{amerika2022my}, and theorists have examined how these systems reshape authorship and intention~\cite{manovich2024artificial}.


More broadly, research on external cognition establishes how explicit, manipulable representations support reasoning~\cite{scaife1996external,kirsh2010thinking}, echoing constructionist accounts of ``objects to think with''~\cite{papert1980mindstorms}. Bricolage similarly emphasizes how intentions and possibilities emerge through exploratory engagement with available materials~\cite{turkle1990epistemological,vallgaarda2015interaction}. Recent HCI research examines such practices among artists working with machine learning, highlighting how AI's increasing complexity and platformization constrain opportunities for bricolage~\cite{sanchez2026artists}.
While these perspectives establish the reflective value of externalizing and manipulating creative intentions, they leave open how reflection and AI feedback configuration intersect when a shared, revisable representation supports both artists' thinking and AI feedback.


\subsection{Scaffolding Computational Feedback}

Although human feedback plays an important role in creative practice, limited access to timely and diverse perspectives~\cite{johnston2026codesigning,krishnakumaran2021ready,crain2017share,foong2021crowdfolio}, alongside social and psychological barriers, motivates computational alternatives.
Early systems such as iCanDraw and Sketchtivity provided corrective and personalized sketching guidance~\cite{dixon2010icandraw,williford2017sketchtivity}. More recent systems situate feedback directly within visual artifacts: VizCrit~\cite{li2026vizcrit} generates visual annotations, while ArtKrit~\cite{ma2025computational} produces adaptive composition guides from image analysis.

As multimodal LLMs become more capable, researchers have shifted from improving model outputs toward scaffolding feedback interactions. Prior systems embed contextual information in different ways. DesignMentor~\cite{ahn2026answer} draws on Cognitive Apprenticeship to scaffold prompting and support reflective design reasoning. Persona-based systems instead contextualize feedback through multiple simulated perspectives, broadening the range of viewpoints~\cite{chen2026critiquecrew,shin2025postermate, benharrak2024writer}, supporting sensemaking and ideation~\cite{choi2025proxona}, and surfacing perspectives that designers might otherwise overlook~\cite{shin2025postermate}. 
In these systems, context mainly specifies the evaluative standpoint from which feedback is given and is largely set up before feedback is generated. Impressona~\cite{benharrak2024writer} goes further, letting writers revise reader personas after seeing the resulting feedback, which shows that contextual configuration can itself become part of the interaction. Beyond evaluative perspectives, contextualization can also draw on creators' own preferences. In visual art-making, Johnston et al.~\cite{johnston2026codesigning} identify artists' requirements for configurable AI feedback through co-design. ArtMentor~\cite{zheng2025artmentor} demonstrates how MLLMs can assist teachers in evaluating artwork, while Artly~\cite{rajabli2026artly} personalizes critique through editable style tags extracted from visual references and configurable feedback preferences.

Table~\ref{tab:comparison} compares our prototype with prior systems. AI feedback systems have explored revisable evaluative perspectives, such as Impressona's reader personas~\cite{benharrak2024writer}, and artistic preferences, such as Artly's style tags and expertise settings~\cite{rajabli2026artly}, with less emphasis on artists' evolving intentions, creative stages, and decisions as part of the revisable basis of critique. DesignerlyLoop does make design intent revisable, but as a way to form intent that guides what an LLM generates, not as the basis for critique of work the creator has made~\cite{wang2026designerlyloop}. 
Our prototype puts the artist's own intentions, not only a reviewer persona or style tags, into the revisable basis of critique: each feedback item cites the cards behind it, showing how the AI read those intentions, and corrections made in chat can be saved as cards that carry across artwork revisions.
Using it as a research instrument, we trace this loop across artists' ongoing work to see how configuring AI critique becomes intertwined with reconsidering their intentions.



\begin{table*}[t] \caption{Comparison with prior systems that contextualize feedback on creators' work or support the revision of context and intent in human--AI interaction. \textit{Relation} indicates whether our prototype inherits, combines, or extends capabilities documented in the compared systems. A dash indicates that no corresponding mechanism is described; N/A indicates non-applicability.} \label{tab:comparison}
\centering
\small
\setlength{\tabcolsep}{4pt}
\renewcommand{\arraystretch}{1.15}
\begin{tabularx}{\textwidth}{
    @{}
    >{\raggedright\arraybackslash}p{0.15\textwidth}
    >{\hsize=0.85\hsize\raggedright\arraybackslash}X
    >{\hsize=0.90\hsize\raggedright\arraybackslash}X
    >{\hsize=1.00\hsize\raggedright\arraybackslash}X
    >{\hsize=0.85\hsize\raggedright\arraybackslash}X
    >{\hsize=1.40\hsize\raggedright\arraybackslash}X
    l
    @{}
}
\toprule

\textbf{Dimension} &
\shortstack[l]{\textbf{Mosaic}\\
\cite{kim2017mosaic}} &
\shortstack[l]{\textbf{Impressona}\\
\cite{benharrak2024writer}} &
\shortstack[l]{\textbf{DesignerlyLoop}\\
\cite{wang2026designerlyloop}} &
\shortstack[l]{\textbf{Artly}\\
\cite{rajabli2026artly}} &
\textbf{Ours} &
\textbf{Relation} \\

\midrule
\multicolumn{7}{@{}l}{
    \textit{\textbf{Contextual Information}}
} \\
\addlinespace[2pt]

Primary output &
Human critique &
AI writing feedback &
Design reasoning and proposals &
AI artwork critique &
AI artwork critique &
Inherited \\

Internal context &
Process, intent, concerns &
-- &
Design goals and constraints &
Style, expertise, feedback needs &
Intent, stage, concerns, constraints &
Inherited \\

External context &
-- &
Reader personas &
-- &
-- &
Evaluative perspectives &
Inherited \\

\midrule
\multicolumn{7}{@{}l}{
    \textit{\textbf{Interaction Mechanisms}}
} \\
\addlinespace[2pt]

Context representation &
Annotated WIPs &
Attribute pairs &
Intent and reasoning nodes &
Style tags and settings &
Internal and external cards &
Combined \\

Context revision &
Caption and WIP updates &
Persona editing &
Intent and reasoning curation &
Tag editing and selection &
Card editing and selection &
Combined \\

Context references in critique &
WIPs and captions &
Persona attributes &
N/A &
Selected style tags &
Individual context cards &
Extended \\

Output-to-context revision &
Manual caption updates &
Manual persona refinement &
Output-to-node conversion &
AI-suggested style tags &
AI-suggested cards from discussion &
Extended \\

Context reuse &
Project history across WIPs &
Repeated persona use &
Linked design nodes &
Selected style tags &
Across artwork versions; personal library &
Extended \\

Context versioning &
Annotated WIP history &
Feedback and text history &
Saved reasoning chains &
-- &
Restorable context sets linked to feedback &
Extended \\

\midrule
\multicolumn{7}{@{}l}{
    \textit{\textbf{Empirical Investigation}}
} \\
\addlinespace[2pt]

Study setting &
Four-week online deployment &
60-min session; own texts &
Two 30-min sessions; predefined problems &
$\sim$30-min session; own illustrations &
Two-week field deployment; one week per condition; own ongoing work &
\\

Empirical focus &
Process sharing and reflection &
Use and perceptions of reader personas &
Intent formation and alignment &
Perceptions of personalized critique &
Interplay of critique configuration and creative reflection &
\\

\bottomrule
\end{tabularx}
\Description{A comparison table with five systems as columns: Mosaic, Impressona, DesignerlyLoop, Artly, and ours, plus a Relation column. Rows are grouped into three sections: contextual information (primary output, internal context, external context), interaction mechanisms (how context is represented, revised, referenced in critique, updated from output, reused, and versioned), and empirical investigation (study setting and focus). Our system is the only one that has both internal and external context. The Relation column marks the contextual information rows as inherited, context representation and revision as combined, and the remaining mechanisms as extended beyond prior systems.}
\end{table*}

\section{Method}


We conducted a two-week comparative field deployment with 11 professional illustrators and concept artists using two closely matched AI feedback interfaces: a baseline in Week 1 and a version that materialized context as editable cards in Week 2.


\subsection{Research Approach and Study Design}


Drawing on Comparative Structured Observation (CSO)~\cite{mackay2025comparative}, we treated the two conditions as contrasting design variants for qualitative comparison. CSO borrows the structure of controlled experiments to generate comparable experiences with closely matched design variants, but emphasizes observation of use and participants' comparative reflections rather than hypothesis testing. In our study, the two interfaces differed primarily in whether contextual information was materialized as explicit, editable cards, allowing us to examine how artists engaged with these different representations and how their practices evolved through repeated use.
Following prior longitudinal evaluations of creativity-support tools~\cite{liu2026artkrit}, we situated this comparison within a two-week field deployment, allowing feedback needs to emerge naturally as artworks and creative concerns developed.




We used a fixed condition order, with the baseline preceding the context card system, to first observe participants' engagement with a conventional AI feedback workflow before introducing context cards. Given potential learning and carryover effects, as well as variation in artworks and creative stages across weeks, we used cross-condition comparisons to characterize differences in practices and experiences rather than attribute them causally to context materialization. Because each condition lasted only one week, our analysis focuses on how contextual practices developed across repeated interactions within the study period, rather than whether these practices became lasting changes in artists' creative routines.

\begin{table*}[t]\caption{Demographic and AI Usage Details of Participants}\label{tab:demographics}
\centering
\footnotesize
\setlength{\tabcolsep}{3pt}
\renewcommand{\arraystretch}{1.1}

\begin{tabularx}{\textwidth}{
    c
    l
    c
    >{\raggedright\arraybackslash}X
    >{\raggedright\arraybackslash}X
    c
    c
}
\toprule

\textbf{ID} &
\textbf{Role} &
\textbf{YoE} &
\textbf{Creative Tools} &
\textbf{GenAI Tools Used} &
\multicolumn{2}{c}{\textbf{Prior AI Use in Artwork}} \\

\cmidrule(lr){6-7}

&&&
&&
\textbf{Analysis} &
\textbf{Discussion} \\

\midrule

P1  & Illustrator
    & 10
    & Photoshop
    & ChatGPT, Gemini, Grok, AI Mirror
    & \checkmark
    & \checkmark \\

P2  & Illustrator
    & 10
    & Photoshop, Clip Studio Paint
    & ChatGPT
    &
    & \\

P3  & Concept Artist
    & 9
    & Photoshop, Blender
    & Gemini
    & \checkmark
    & \checkmark \\

P4  & Illustrator, Concept Artist
    & 7
    & Procreate, Clip Studio Paint
    & ChatGPT, Gemini
    &
    & \\

P5  & Illustrator
    & 15
    & Photoshop, Clip Studio Paint
    & ChatGPT, Gemini
    & \checkmark
    & \\

P6  & Illustrator
    & 20
    & Photoshop, Procreate, Clip Studio Paint
    & Gemini
    & \checkmark
    & \checkmark \\

P7  & Concept Artist
    & 10
    & Photoshop, Blender
    & Midjourney, Stable Diffusion, ChatGPT, Gemini
    &
    & \\

P8  & Concept Artist
    & 4
    & Photoshop
    & ChatGPT, Gemini
    & \checkmark
    & \checkmark \\

P9  & Concept Artist
    & 5
    & Photoshop, Blender
    & ChatGPT, Gemini
    & \checkmark
    & \checkmark \\

P10 & Concept Artist
    & 25
    & Photoshop, Clip Studio Paint, Blender
    & Midjourney, Stable Diffusion, ChatGPT, Gemini, Seedance 2.0
    & \checkmark
    & \checkmark \\

P11 & 2D Animator, Illustrator
    & 15
    & Clip Studio Paint
    & ChatGPT, Claude
    & \checkmark
    & \checkmark \\

\bottomrule
\end{tabularx}

\Description{The table lists participants by ID, role, years of experience (YoE), creative tools, GenAI tools used, and prior AI use in artwork for analysis and discussion.}
\end{table*}

\subsection{Participants}
We recruited 11 professional digital artists (ages 25--45, $M=32$), including five concept artists and six illustrators (4--25 years of professional experience, $M=12$). Detailed participant information is provided in Table ~\ref{tab:demographics}. Participants were recruited through personal referrals and email outreach. All participants received US\$221 for completing the two-week study. The payment was based on the local minimum wage standards.


\subsection{Two-Week Deployment Procedure}
\begin{figure*}[ht]
  \centering
  \includegraphics[width=\textwidth]{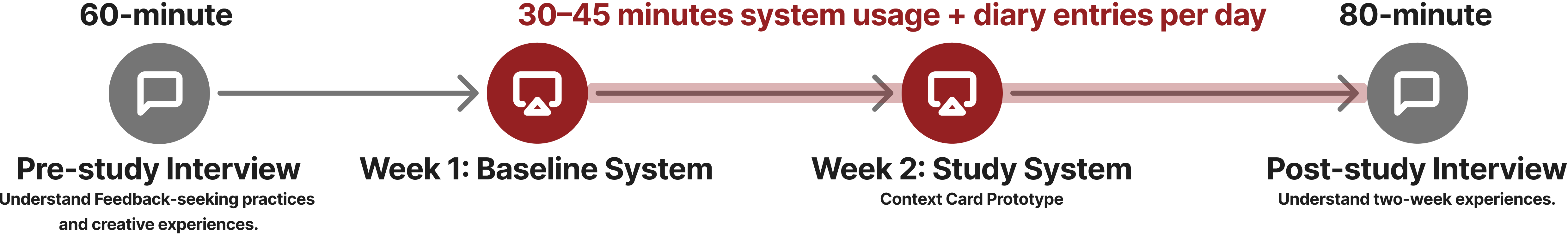}
  \caption{
  Timeline of the two-week deployment procedure.
  }
  \Description{The figure shows the timeline of a two-week deployment study. It begins with a 60-minute pre-study interview to understand participants' feedback-seeking practices and creative experiences. Participants then use the baseline system during Week 1 and the Context Card Prototype during Week 2, with 30–45 minutes of system use and daily diary entries during each week. The study concludes with an 80-minute post-study interview to understand participants' two-week experiences. Arrows connect the four stages chronologically.}
  \label{fig:method}
\end{figure*}

The IRB-approved study included a 60-minute pre-study interview, approximately 10 hours of tool use over two weeks, daily diary entries, and an 80-minute post-study interview. We informed participants about their rights and obtained their consent to proceed. The pre-study interview examined participants' feedback-seeking practices and creative experiences. Participants used the baseline system during Week 1 and the study system during Week 2, typically for 30--45 minutes per day with flexibility in session length. Their task was to provide context, seek feedback, and discuss further to gain insight into their work. After each daily session, participants were asked to record reflections on the system, their thoughts, and their overall experience in a diary entry. 

At the end of Week 2, we conducted post-study interviews. Participants revisited interactions from both conditions and reflected on how they communicated and adapted context as their work evolved, as well as how they responded to AI feedback. We also used participants' daily logs to probe specific interactions and experiences in greater depth, and discussed how AI feedback fit into their broader creative practice.


\subsection{Research Prototype for Materializing Contextual Information}
We developed two closely matched AI feedback interfaces. Both supported artwork upload, feedback requests, and follow-up discussion; the Context Card system additionally materialized contextual information, making it available for inspection and reconfiguration.

\begin{table*}[t]\caption{Predefined Context Types, Categories, and Operational Meaning}\label{tab:context-types}
  \centering
  \small
  \begin{tabular}{
    @{}
    p{0.13\textwidth}
    p{0.22\textwidth}
    p{0.59\textwidth}
    @{}
  }
    \toprule
    \textbf{Category} &
    \textbf{Context type} &
    \textbf{Operational meaning} \\
    \midrule

    Internal &
    Artist expertise &
    Relevant experience or knowledge that the artist brings to the work. \\

    Internal &
    Artwork genre &
    The genre, medium, or broader framing through which the artwork may
    be understood. \\

    Internal &
    Artwork intention &
    What the artist intends the work to communicate or accomplish. \\

    Internal &
    Creative stage &
    The artwork's current stage of development and the decisions that
    remain open. \\

    Internal &
    Reference direction &
    A relevant visual or conceptual comparison, without assuming that
    it directly influenced the artist. \\

    Internal &
    Feedback challenge &
    An uncertainty, difficulty, or constraint that may affect what
    feedback would be useful. \\

    Internal &
    Feedback aspect &
    A particular aspect of the artwork that the artist wants the
    feedback to address. \\

    Internal &
    Desired actionability &
    The form or degree of practical guidance that the artist wants from
    the feedback. \\

    \midrule

    External &
    Reviewer role &
    The professional, creative, academic, production, or audience
    perspective from which feedback is offered. \\

    External &
    Cultural influence &
    A cultural or artistic tradition that provides a relevant
    interpretive lens. \\

    External &
    Aesthetic taste &
    The visual, material, narrative, or emotional qualities favored by
    the feedback perspective. \\

    External &
    Reviewer preferences &
    The general evaluative criteria or dimensions prioritized by the
    feedback perspective. \\

    External &
    Trajectory familiarity &
    The perspective's degree of familiarity with the artist, project,
    medium, genre, or intended audience. \\

    \bottomrule
  \end{tabular}

  \Description{A table grouping the prototype's predefined context types into internal context about the artist, artwork, and feedback goals, and external context defining the feedback perspective.}
\end{table*}

\subsubsection{Operationalizing Context}
Building on prior work, we operationalized contextual information in two forms \cite{cheng2020critique,guo2023creators, crain2017share, kou2018beginner, gao2019communication}. \emph{Internal context} described the artist, artwork, creative process, and current feedback needs, whereas \emph{external context} specified the interpretive or evaluative standpoint from which feedback should be generated. Table~\ref{tab:context-types} summarizes the predefined context types supported by the prototype. These types were intended to cover recurring forms of contextual information observed in prior work, rather than constitute an exhaustive taxonomy of creative context.
We materialized contextual information as editable \emph{context cards}. 
Cards derived from participants' own input were distinguished from AI-suggested cards through visible provenance labels. 
Participants could create, edit, activate, or deactivate cards; active internal and external cards together formed the \emph{context configuration} grounding each feedback request.

\begin{figure*}[ht]
  \centering
  \includegraphics[width=\textwidth]{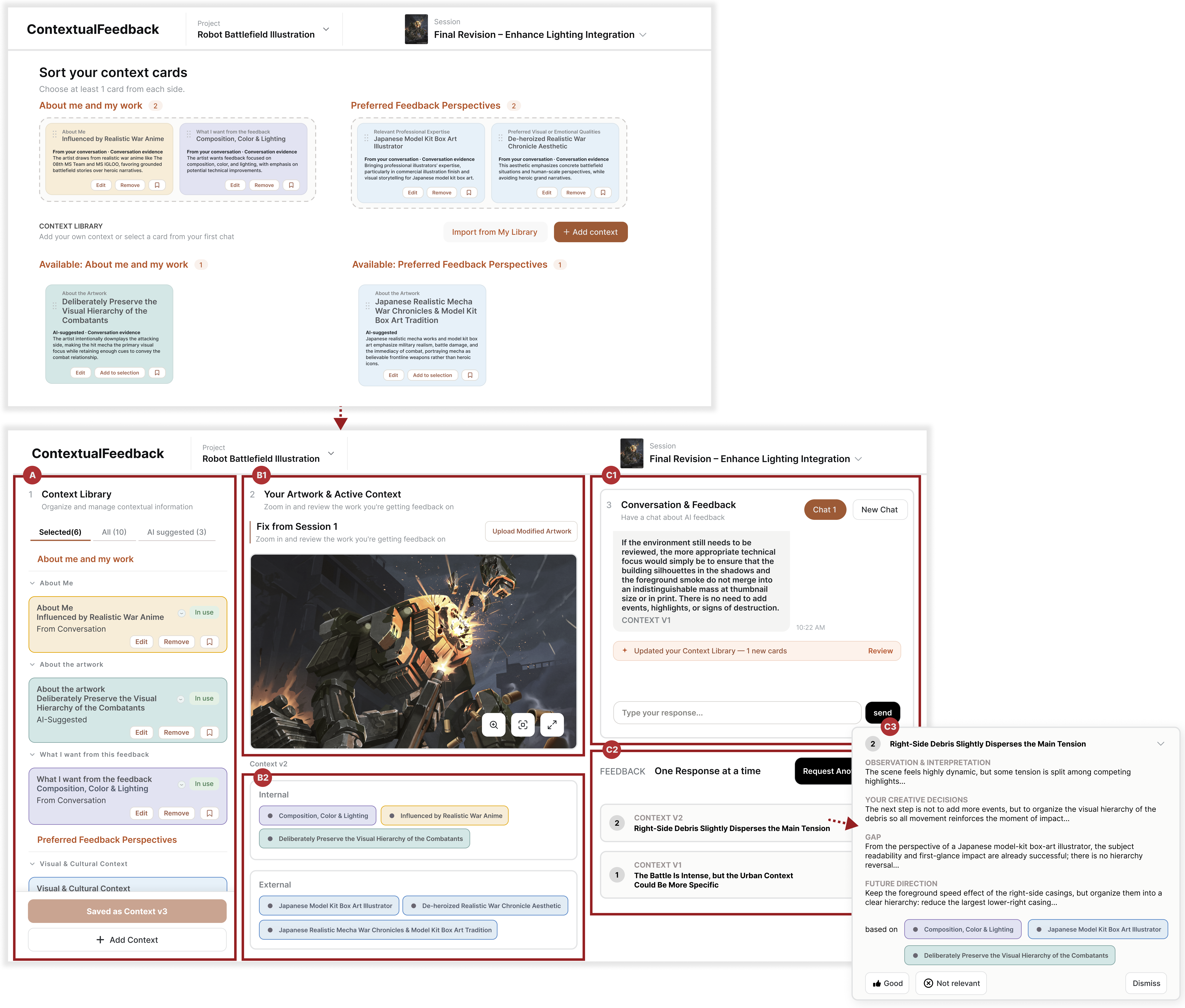}
  \caption{
  The UI of the Context Card Prototype. After the initial Context Card Selection, artists enter the main interface, which consists of three panels: (A) Contextual Library, where artists can modify their context configuration; (B) Artwork and Active Context, which displays the current-stage artwork and context cards; and (C) Conversation \& Feedback, where artists request and review AI feedback.
  }
  \Description{The figure shows the Context Card Prototype in two stages. The upper portion shows the initial Context Card Selection interface, where artists sort and select context cards about themselves, their work, and their preferred feedback perspectives. An arrow leads to the main interface below, which is divided into three panels: A, Contextual Library, for organizing and modifying contextual information; B, Artwork and Active Context, showing the current artwork and the context cards being used; and C, Conversation \& Feedback, showing the AI feedback conversation and feedback responses. A feedback detail panel on the right provides an observation, interpretation, creative decisions, gap, and future direction based on the selected contextual information.}
  \label{fig:system_ui}
\end{figure*}

\begin{figure*}[ht]
  \centering
  \includegraphics[width=\textwidth]{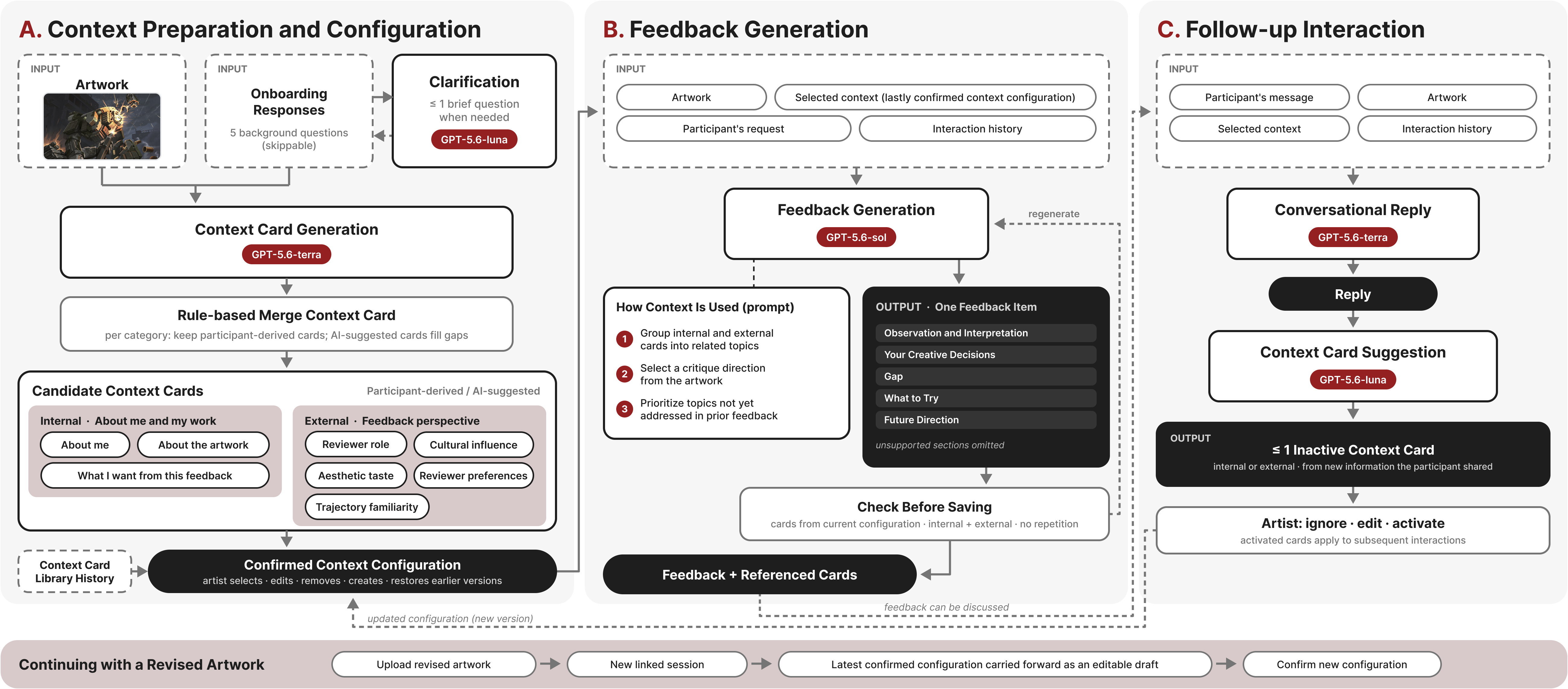}
  \caption{System diagram of the Context Card Prototype. 
  }
  \Description{A flow diagram with three side-by-side panels and a strip along the bottom. Panel A, Context Preparation and Configuration: after onboarding, GPT-5.6-terra generates candidate internal and external context cards from the artwork and the artist's responses. A rule-based step then merges the cards within each category, keeping participant-derived cards and using AI-suggested cards only to fill gaps. Participants review the cards and confirm a context configuration. Panel B, Feedback Generation: GPT-5.6-sol generates one feedback item from the artwork, the active internal and external context, the participant's request, and the interaction history. The prompt specifies how context cards inform the feedback, and the item is checked before saving. Panel C, Follow-up Interaction: GPT-5.6-terra replies to the participant's messages, and GPT-5.6-luna may suggest one inactive context card. Cards the participant activates update the configuration. The bottom strip shows how a revised artwork continues in a linked session with the latest configuration carried forward as an editable draft.}
  \label{fig:appendix_system_diagram}
\end{figure*}

\subsubsection{Implementing Context-Materialized Interaction}
We implemented the context card system as a web-based prototype (Fig.~\ref{fig:system_ui}; system diagram in Fig.~\ref{fig:appendix_system_diagram}). Artists organized their work into \textit{projects}, each typically corresponding to one artwork, and created \textit{sessions} within a project as they returned to the work, often at different points in its development. Each session followed three stages: (1) context preparation and configuration, (2) feedback generation, and (3) follow-up interaction. We describe each stage below.



\paragraph{Context Preparation and Configuration.}
When starting a new project, artists uploaded the artwork they wanted feedback on and answered five sequential questions about its \textit{background information}: intended meaning, creative stage, desired feedback focus, preferred reviewer or audience perspective, and other relevant context. Artists could skip any question, and the system could ask one brief clarification question when a response was unclear. This onboarding was identical across conditions; in the baseline, responses were provided to the model as context, whereas in the context card system they were used to generate context cards.

Using the artwork and the artist's responses, GPT-5.6-terra generated candidate context cards of two kinds (Table~\ref{tab:context-types}, Fig. \ref{fig:appendix_system_diagram}-A): \textit{internal} cards describing the artist, artwork, creative process, and current feedback needs, and \textit{external} cards specifying the evaluative perspective from which feedback should be offered. Each non-skipped response yielded at least one card preserving the participant’s stated meaning. The system could also suggest supplementary cards for contextual dimensions not yet represented. A rule-based step then merged the candidates within each category, retaining artist-derived cards wherever available and using AI-suggested cards only to fill remaining gaps.

The resulting cards were presented grouped by category, with provenance labels distinguishing artist-derived from AI-suggested cards. 
Artist-derived cards were active by default, while AI-suggested cards were initially inactive. Artists could activate, edit, remove, or create cards, and save cards to a personal library for reuse across projects.

After confirming the configuration, artists entered the feedback workspace, where they could continue modifying the configuration at any time (Fig. \ref{fig:system_ui}-A, B2). They could also restore an earlier configuration, which created a new current version while preserving the configuration originally associated with each prior conversation and feedback. 



\paragraph{Feedback Generation.}

Participants requested feedback based on the current artwork and confirmed context configuration. For each feedback request (Fig.~\ref{fig:system_ui}-C2, Fig.~\ref{fig:appendix_system_diagram}-B), GPT-5.6-sol received the artwork, active context cards, the participant's request, and the recent interaction history, including earlier chat and feedback in the same conversation. When participants continued with a revised artwork, it also received their revision note and recent history from the previous artwork's conversation. Unlike conversation history, active context cards could be carried forward across successive sessions as explicit contextual information. The prompt instructed the model to prioritize active cards under any circumstance. Each request produced one feedback item, a structured response distinct from the conversational replies described below.

The prompt specified how cards should inform feedback. The model first grouped internal and external cards into related topics, then selected a critique direction based on the artwork and prioritized relevant topics. When artists requested further feedback without changing the context configuration, the model favored previously unaddressed topics. Internal cards grounded how the feedback related to the artist's intentions and needs, while the selected external cards were combined into a single feedback perspective (e.g., reviewer role and aesthetic taste as complementary aspects).

Each \textit{feedback item} could contain five sections: \textit{Observation and Interpretation}, connecting visible evidence to its possible effects; \textit{Your Creative Decisions}, relating that evidence to the participant’s stated intentions; \textit{Gap}, assessing alignment from the configured feedback perspective; \textit{What to Try}, proposing a concrete revision and rationale; and \textit{Future Direction}, identifying broader possibilities for developing the work. Sections not supported by the artwork and stated context were omitted. Each item cited the internal and external cards that informed it, making its contextual basis visible. Before saving, the system verified that cited cards belonged to the request's configuration, that both internal and external cards were cited, and that the content did not substantially repeat earlier feedback.



\paragraph{Follow-up Interaction.}

Participants could discuss the artwork or feedback using the currently confirmed context configuration (Fig.~\ref{fig:system_ui}-C1). GPT-5.6-terra generated conversational replies based on the artwork, selected context, interaction history, and the participant's message (Fig. \ref{fig:appendix_system_diagram}-C). After each reply, GPT-5.6-luna could suggest one inactive context card based on new information the participant shared. Suggested aspects were classified as internal or external based on their relevance. Participants could ignore, edit, or activate them for subsequent interactions.

\paragraph{Continuing with a Revised Artwork.}
Participants could upload a revised artwork and create a linked session, carrying forward the latest confirmed context configuration as an editable draft. Participants could revise it before confirming a new configuration, while the preceding artwork, context, and feedback history remained unchanged.

\begin{figure*}[ht]
  \centering
  \includegraphics[width=\textwidth]{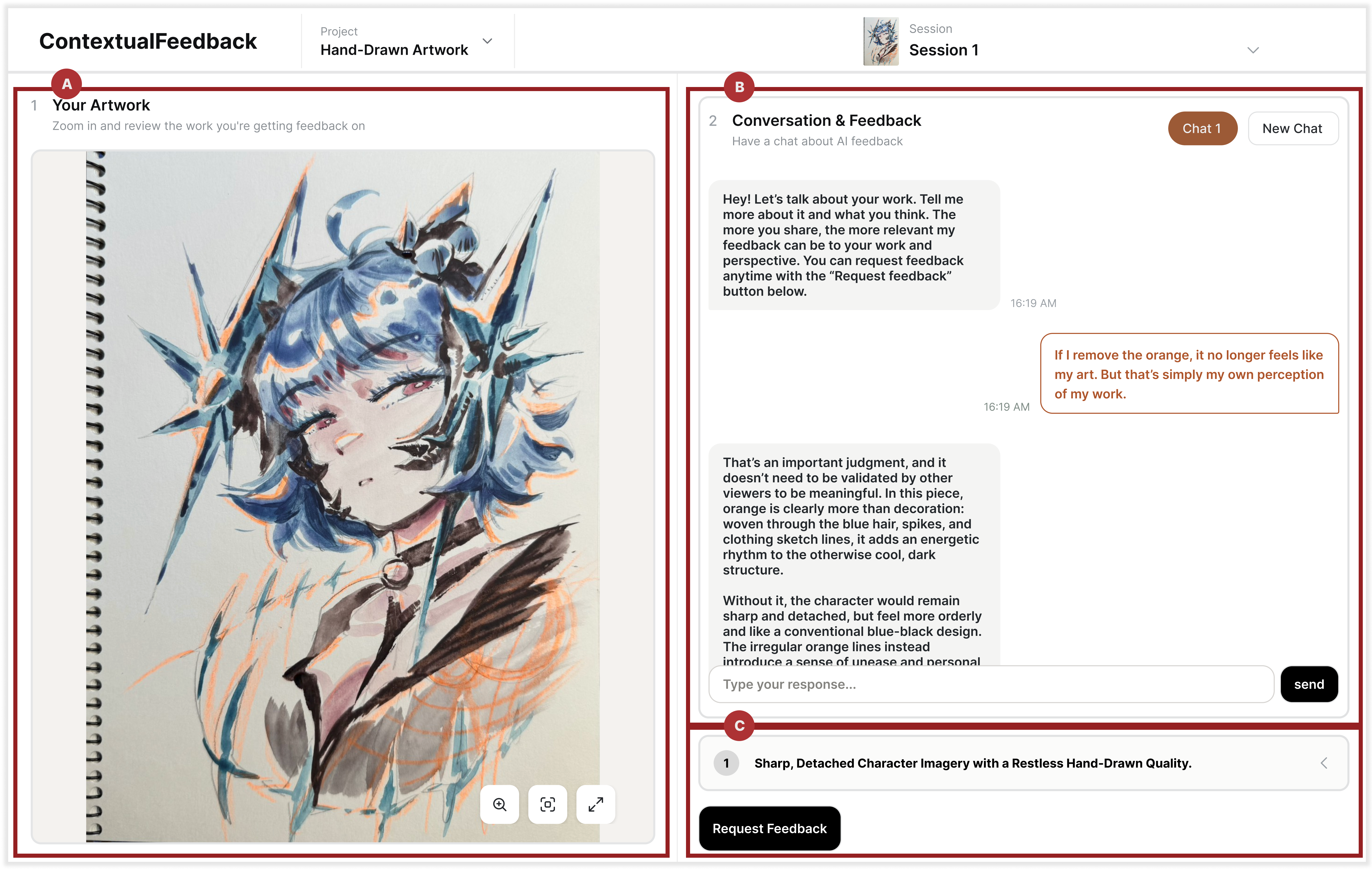}
  \caption{
  The baseline main UI. It contains three panels: (A) Current Artwork, displaying the artwork currently being reviewed; (B) Conversation \& Feedback, providing a chat interface for interacting with the AI; and (C) Feedback History, where artists can request and review previous feedback.
  }
  \Description{The figure shows the baseline main UI with three panels. Panel A displays the current-stage artwork. Panel B contains a chat interface for interacting with the AI and requesting feedback. Panel C provides controls for requesting feedback and displays historical feedback responses.}
  \label{fig:baseline_system_ui}
\end{figure*}

\subsubsection{Baseline Interaction}
The baseline used the same artwork upload, onboarding, feedback, conversation, model configuration, and participant-facing feedback structure, but removed the context-card layer (Fig. ~\ref{fig:baseline_system_ui}). After onboarding, participants proceeded directly to the feedback workspace, where their responses to the same five questions about the artwork during onboarding were provided to the AI as background information for feedback generation. They could continue refining their requests through conversation, but could not explicitly inspect, select, edit, deactivate, or version contextual information. Thus, the baseline preserved contextual grounding while leaving it embedded in the interaction. Baseline participants could similarly continue with a revised artwork; their prior onboarding responses were carried forward as background information.

\subsubsection{System Implementation in both conditions.}
Both conditions' systems were implemented using the OpenAI Responses API with task-specific GPT-5.6 models\footnote{GPT-5.6, https://openai.com/index/gpt-5-6/}. 
The model selection was designed to balance response speed and feedback quality, using lighter-weight models for conversational interactions and a more capable model for generating structured feedback.



\subsection{Data Collection and Analysis}
We collected three complementary sources of data throughout the deployment: system interaction logs, daily diary entries, and pre- and post-study interview recordings. Interaction logs captured participants' artwork sessions, feedback requests, conversations, and, in the context-materialized condition, context-card and configuration changes. Daily diaries documented participants' immediate reflections after use. Interviews provided retrospective accounts of their feedback-seeking practices and allowed participants to revisit and explain specific interactions observed in the logs.

We followed Braun and Clarke’s six-phase approach to conduct reflexive thematic analysis~\cite{braun2019reflecting}. One lead researcher generated initial codes from interview transcripts and diary entries. To develop themes, we collated all codes onto a shared digital canvas and organized them through two passes. We first arranged the codes in reference to our two research questions, and then clustered codes that shared similar topics through cross-participant and cross-condition comparison. Candidate themes were reviewed against the coded data and the full dataset, and iteratively refined as the themes were finalized. Two additional authors reviewed the data and discussed the evolving code development and themes with the lead researcher, helping refine their interpretation and boundaries.


For the behavioral data, we analyzed the daily JSON usage logs collected across the study. 
We parsed the logs into per-participant interaction visualizations, capturing context-card actions, feedback requests, and chat histories. From these logs, we also counted each participant's sessions, artworks, feedback items, and saved card sets, coded the stage of each artwork, and the content category of each card. To trace how cards shaped feedback, we took pairs of consecutive feedback items on the same artwork between which the artist changed only the saved card set, and coded whether the second item cited each added card and whether that card set its main advice. 
We then conducted a deductive analysis using the themes developed from the interviews and diaries as an analytic framework.
For each theme, we examined the interaction traces for corresponding behaviors across participants and conditions. 




\section{Findings}
\label{sec:Findings}
We first present a case study to illustrate how contextual information evolved within one artist’s creative process, before turning to cross-participant findings organized around our two research questions. Across both questions, the same card actions (adding, correcting, and removing cards) often served two purposes at once: they influenced the outcome of the next feedback (Sec.~\ref{sec:findings-rq1}) and changed how artists thought about their own work (Sec.~\ref{sec:findings-rq2}). 


\begin{figure*}[ht]
  \centering
  \includegraphics[width=\textwidth]{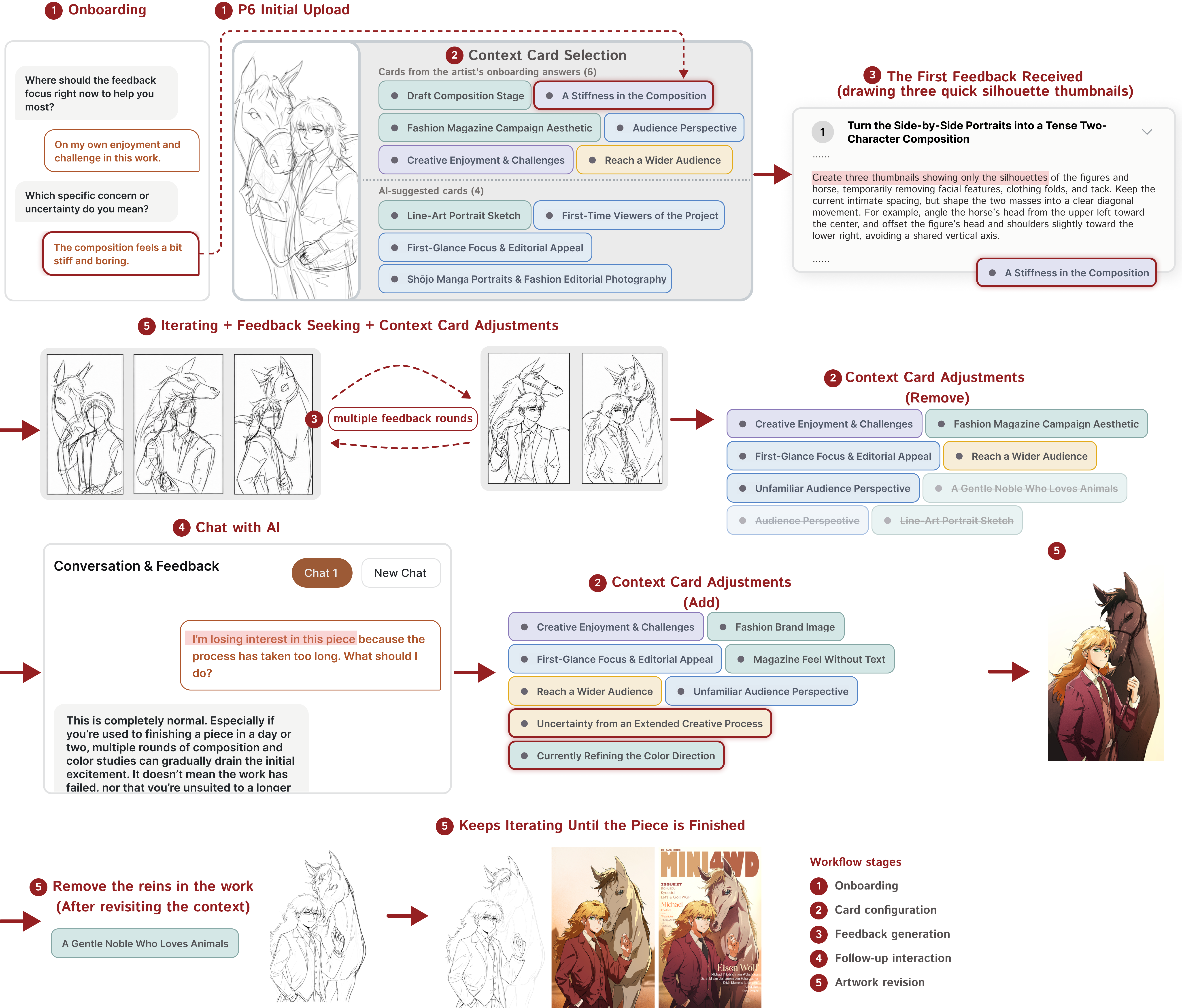}
  \caption{
  An example workflow of P6 interacting with the Context Card Prototype, illustrating iterative feedback-seeking and adjustments to contextual information across creative stages.
  }
  \Description{The figure illustrates P6's workflow when interacting with the Context Card Prototype. The workflow begins with an initial artwork upload and selection of context cards. P6 receives an initial AI feedback response based on the selected context, then iterates on the artwork while seeking additional feedback. During the process, P6 removes one context card and later adds two new context cards related to the extended creative process. The workflow continues through multiple iterations of artwork refinement, feedback seeking, and context card adjustments, ending with a completed illustrated piece.}
  \label{fig:case_study}
\end{figure*}

\subsection{Case Study: An Illustrative Trajectory of P6's Evolving Context}
We trace P6's trajectory through one artwork, from an initial line sketch to the finished piece (Fig.~\ref{fig:case_study}). Her experience illustrates how she reconsidered and reconfigured contextual information repeatedly as both the artwork and her own concerns changed.

P6 began with fan art of an obscure character: an animal-loving noble standing beside a horse. When her onboarding responses were materialized as context cards, she noticed that none captured an important goal, which is to make the piece engaging even to viewers unfamiliar with the character. She therefore added a card herself, \textit{``Reach a wider audience,''} explaining that \textit{``even if no one recognizes the character, I still want it to be compelling.''} 

One card captured P6's concern about stiffness in the sketch's composition. In response, the system suggested exploring alternatives; P6 produced several compositions and posted them on Instagram to compare the system's preference with those of other viewers. Although she and several friends preferred a different composition, P6 deliberately chose the system's recommendation. \textit{``I am always in my comfort zone, so I wanted to see whether following the system could help me learn something different.''} She described this as ``\textit{a bit like having a dialogue with myself.}'' Later, however, she drew a boundary. The system repeatedly suggested that the noble physically touch the horse to strengthen their intimacy, drawing on P6's description of him as an animal lover. Although she agreed that the hand pose remained unresolved, the gesture felt ``\textit{too intimate}'' for the relationship she intended. She rejected the recommendation. 

Context also prompted P6 to reconsider her own visual choices. While revisiting the characterization of the noble as an \textit{animal lover}, she noticed that the reins she had drawn in his hand felt inconsistent with how she understood the character: ``\textit{if he likes animals, then maybe there shouldn't be reins.}'' She consequently removed them, attributing the change to reflecting on the character while discussing the work with the system. 

As the artwork progressed, P6 increasingly used context to mark what remained open for consideration. After moving beyond line art, she removed cards about earlier sketching concerns, explaining that the removal of cards helped ``\textit{clean up the thoughts in my head}'': once a stage was finished, she no longer needed to keep agonizing over it. Yet the long feedback process also created friction. P6 normally finished work quickly through ``\textit{a burst of momentum,}'' but repeated cycles of finding and resolving problems eventually left her feeling that ``\textit{my emotional side kind of disappeared}'' and unsure why she had wanted to draw the piece in the first place. She captured this uncertainty in her context configuration and removed the card when she regained confidence, making the changing configuration reflect shifts in how she understood her own progress.

P6 nevertheless came to see value in this friction. The slower process forced her to confront compositional problems she would normally ``\textit{just ignore,}'' and she described repeatedly reconsidering whether a choice was better as something she needed to practice. She ultimately finished the piece and returned to show the system the result: ``\textit{we had talked for so long---how could it not see what it looked like finished?}'' 

P6's trajectory does not stand for all participants, but it previews dynamics that recurred across the deployment: artists used context to articulate what mattered, revise how the system should interpret their work, and reconsider their own decisions as the work evolved. We unpack these patterns across participants in the following findings.

\begin{table*}[t]\caption{Week~2 engagement and context-card use per participant. \emph{Sess.} counts all sessions, of which \emph{Cont.} were continuations that picked up a revised version of the previous session's artwork. \emph{Art.} counts distinct artworks that received at least one feedback item, and \emph{Type} describes these artworks, based on the uploaded images and the artist's genre card. \emph{E}, \emph{IP} and \emph{F} count artwork-stages (early, in progress, finished) coded from the uploaded images by one author, counting an artwork once for every stage at which it was uploaded. For P8 and one artwork of P11, these stages span different images uploaded under the same artwork. \emph{Fb.} counts feedback items received, and \emph{Chat} counts chat messages the artist sent after onboarding. \emph{Sets} counts saved context-card sets, and \emph{Add.} and \emph{Rem.} count cards added and removed in sets saved within a session after at least one feedback in that session.}\label{tab:participants}
  \centering
  \footnotesize
  \setlength{\tabcolsep}{3pt}
  \begin{tabular*}{\textwidth}{
    @{\extracolsep{\fill}}
    l
    r r
    r p{3.1cm} r r r
    r r
    r r r
    @{}
  }
    \toprule
    &
    \multicolumn{2}{c}{\textbf{Sessions}} &
    \multicolumn{5}{c}{\textbf{Artworks}} &
    \multicolumn{2}{c}{\textbf{Activity}} &
    \multicolumn{3}{c}{\textbf{Context cards}} \\
    \cmidrule(lr){2-3}
    \cmidrule(lr){4-8}
    \cmidrule(lr){9-10}
    \cmidrule(l){11-13}
    \textbf{ID} &
    \textbf{Sess.} & \textbf{Cont.} &
    \textbf{Art.} & \textbf{Type} & \textbf{E} & \textbf{IP} & \textbf{F} &
    \textbf{Fb.} & \textbf{Chat} &
    \textbf{Sets} & \textbf{Add.} & \textbf{Rem.} \\
    \midrule
    P1  & 6  & 0  & 5 & Narrative character illustrations & 1 & 0 & 4 & 84 & 11 & 10 & 6  & 14 \\
    P2  & 7  & 3  & 4 & Robot designs and robot scenes & 0 & 0 & 4 & 12 & 4  & 11 & 10 & 4  \\
    P3  & 11 & 7  & 4 & Architectural environment concepts & 2 & 2 & 1 & 20 & 14 & 12 & 1  & 0  \\
    P4  & 16 & 12 & 3 & Narrative illustrations, a street sketch & 2 & 2 & 0 & 30 & 21 & 28 & 11 & 9  \\
    P5  & 12 & 6  & 6 & Animal characters, a short comic & 2 & 4 & 2 & 26 & 22 & 18 & 1  & 0  \\
    P6  & 12 & 10 & 2 & Fan-art character portraits & 1 & 1 & 2 & 31 & 13 & 25 & 8  & 11 \\
    P7  & 10 & 3  & 5 & Worldbuilding environments and a map & 3 & 0 & 3 & 12 & 25 & 13 & 2  & 0  \\
    P8  & 8  & 0  & 1 & Character illustrations and environment concepts & 1 & 1 & 1 & 30 & 44 & 20 & 20 & 2  \\
    P9  & 10 & 4  & 5 & Buildings and castles, a vehicle design & 0 & 1 & 5 & 26 & 28 & 18 & 8  & 5  \\
    P10 & 9  & 6  & 2 & Fantasy interior environments & 0 & 2 & 1 & 4  & 36 & 14 & 0  & 0  \\
    P11 & 34 & 1  & 5 & Animation frames and promotional stills & 2 & 2 & 5 & 42 & 16 & 45 & 12 & 4  \\
    \midrule
    Total & 135 & 52 & 42 & & 14 & 15 & 28 & 317 & 234 & 214 & 79 & 49 \\
    \bottomrule
  \end{tabular*}

  \Description{A table with one row per participant, P1 to P11, and a total row. Columns report Week 2 sessions and continuations, artworks, a short description of the type of artworks, the number of artwork-stages at the early, in-progress, and finished stages, feedback items and chat messages, saved context-card sets, and cards added and removed after feedback. Artwork types include narrative and character illustrations, environment and architectural concepts, robot and vehicle designs, a short comic, and animation frames. Totals are 135 sessions, 52 continuations, 42 artworks, 57 artwork-stages, 317 feedback items, 234 chat messages, 214 saved sets, 79 cards added, and 49 removed.}
\end{table*}

\subsection{RQ1 Findings: Constructing and Revising Context for Receiving AI Feedback}
\label{sec:findings-rq1}

Context cards first worked outward, on the feedback artists received. In both weeks, artists could tell the AI what they wanted, through onboarding and chat. What cards added was a basis for feedback they could inspect and revise, and whose revisions carried into later sessions. In the following sections, we describe what artists changed in this basis (from logs), why they changed it (from interviews), and what followed each change (from traced sequences of card, feedback, and next move).


\subsubsection{What Context Artists Built and Revised Across the Creative Process}

\begin{figure*}[htbp]
  \centering
  \includegraphics[width=\textwidth,height=0.85\textheight,keepaspectratio]{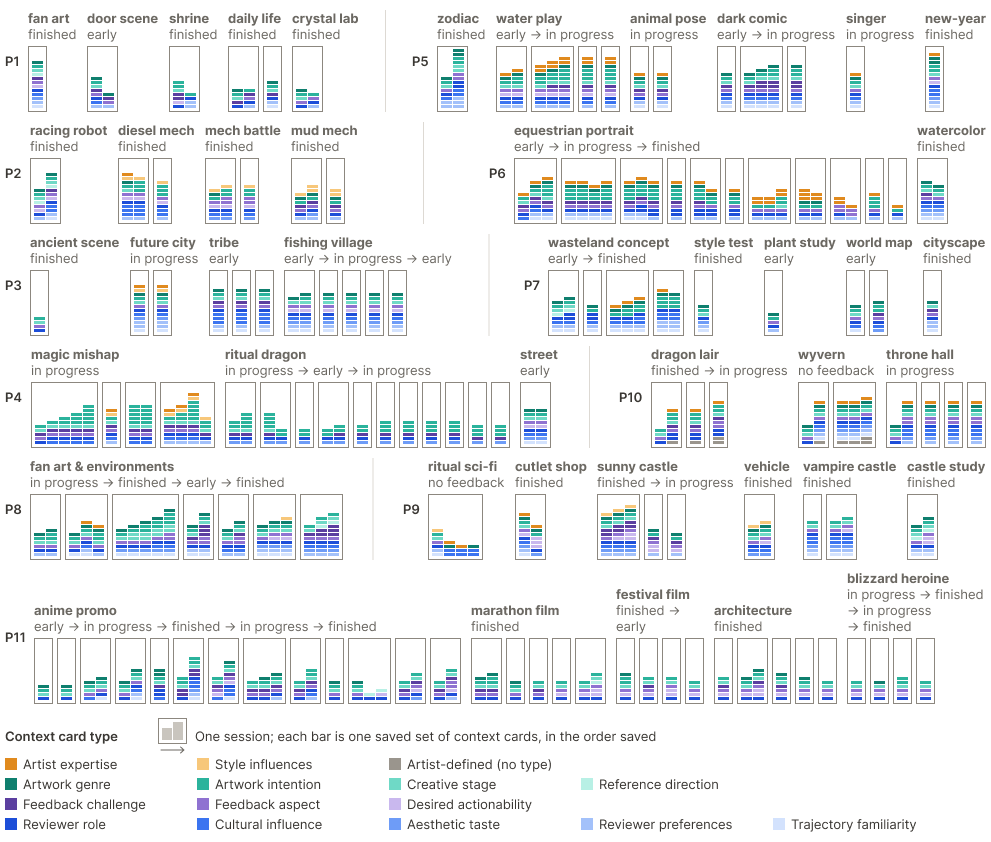}
  \caption{
  Saved context card sets of all eleven artists in Week 2, by artwork and session. Each box is one session, and each bar within it is one saved set, in the order saved, with one stacked block per card colored by its context type (Table~\ref{tab:context-types}). Labels under each artwork name give the stage of the uploaded image, with arrows marking a change of stage across sessions. Shown are 214 saved sets and 1,712 cards from the 129 sessions in which a set was saved.
  }
  \Description{The figure places the eleven artists, labeled P1 to P11, in six rows. Five rows hold two artists side by side, separated by a thin vertical line, P1 and P5, P2 and P6, P3 and P7, P4 and P10, and P8 and P9. P11 fills the last row alone. Within each artist's part of a row, artworks run left to right, each labeled with a short name and, below it, the stage of the uploaded image (early, in progress, or finished). Arrows show how the stage changed across sessions, for example, "early → in progress → finished". Two artworks, one of P9 and one of P10, are labeled "no feedback" instead of a stage. Under each artwork, outlined boxes show the sessions on that artwork in time order. Only sessions with at least one saved set are drawn. Inside each box, vertical bars show each saved set of context cards in that session from left to right, with one stacked block per card, so a taller bar holds more cards. Duplicate cards are drawn as separate blocks. Block colors mark 14 context types: Artist expertise, Style influences, Artwork genre, Artwork intention, Creative stage, Reference direction, Feedback challenge, Feedback aspect, Desired actionability, Reviewer role, Cultural influence, Aesthetic taste, Reviewer preferences and Trajectory familiarity, plus a gray color for artist-defined cards with no type, which appears only in the row of P10. A legend titled "Context card type" at the bottom lists the colors, next to a small key showing that a box is one session and each bar is one saved set. In the row of P8, bars rise step by step within several sessions. In the row of P4, the second artwork spans eleven sessions with mostly short bars of a few cards. In the rows of P3 and P10, bars of the same height and color order repeat across consecutive sessions on one artwork. The row of P11 holds the most sessions, 31 across five artworks, most with one or two short bars.}
  \label{fig:overview}
\end{figure*}

Fig.~\ref{fig:overview} lays out every card set the eleven artists saved in Week 2, by artwork, session, and creative stage. Of the 42 artworks, 12 were uploaded at more than one stage, giving 57 artwork-stages (28 finished, 14 early and 15 in progress).


\paragraph{Engagement across the two weeks}
Compared with Week 1 (Table~\ref{tab:participants}, Appendix~\ref{Appendix_Week1}), artists held 22\% fewer sessions in Week 2, while feedback items and chat messages together changed little. Within this total, feedback items rose by 62\% and chat messages fell by 31\%. Prior AI experience did not align with engagement in either week. Among the three artists with no prior AI use in their artwork (P2, P4 and P7, Table~\ref{tab:demographics}), P2 sent the fewest chat messages in both weeks, while P7 sent the third most in Week 1. The three participants neither engaged alike nor differed as a group from the others.

\paragraph{How the context card set changed}
We count a card set change each time an artist saved a card set that differed from the one saved before. The eleven artists made 97 such changes in Week 2, and 61 of them came after requesting feedback in the same session. Of these 61 changes, 41 only added cards, 8 only removed cards, and 12 did both. Cards were usually added one at a time and removed in batches. Artists varied in how much they changed their sets after feedback. Some mostly added cards (P2, P8, P11), some both added and removed them (P1, P4, P6, P9), and some rarely changed a set once saved (P3, P5, P7, P10).




\paragraph{What changed with creative stage}
What artists' cards focused on also changed with the stage. No early-stage artwork had a card about color or light, but such cards appeared on 27\% of in-progress and 46\% of finished artworks. The same pattern already appears in Week 1, where none of the 31 onboarding early-stage setups mentioned color or light. Context cards that tell the feedback what to leave alone appeared on a similar share of artworks at every stage (43\% / 47\% / 46\%). Finished artworks were also more often set up with cards naming a general viewer and asking whether the work reaches its viewers or market.

\subsubsection{Shaping the Card Set to Steer Feedback}
\label{sec:steer}
Looking more closely at why artists changed the saved card set, artists described in interviews that changing cards steered their next feedback.



\paragraph{Directing Feedback Toward Gaps in Their Own Knowledge}
Some cards pointed toward what the artist wanted to learn. P9 used context cards to seek out unfamiliar concepts. In one project, she stripped her context card configuration down to only a few system-suggested cards, ``the visual development tradition of contemporary science fiction concept design'' and ``the aesthetics of the technological sublime,''  because she was curious to know ``\textit{what thoughts it would give based on those two concepts.}'' P5 treated context cards as keywords for her own inquiry. 

\begin{figure*}[ht]
  \centering
  \includegraphics[width=\textwidth]{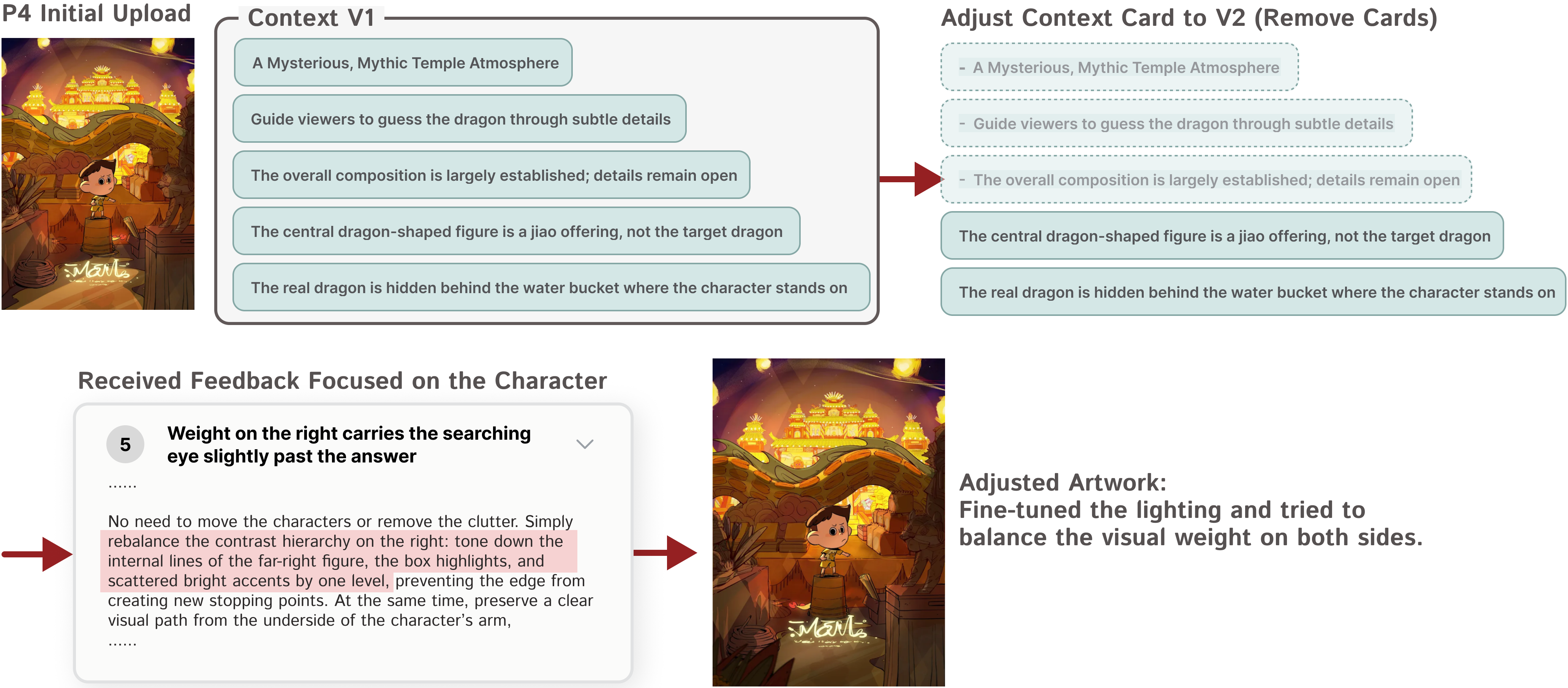}
  \caption{
  P4's example of narrowing the context configuration through interaction with the Context Card Prototype.
  }
  \Description{The figure illustrates P4's process of narrowing the context configuration. P4 initially uploads an artwork depicting a character in a mysterious, mythic temple and selects context cards describing the atmosphere, intended viewer interpretation, composition, and hidden dragon. P4 removes three context cards, leaving two cards that describe the central dragon-shaped figure and the hidden dragon. The resulting feedback focuses on the character and recommends rebalancing the visual weight on the right side without moving the character or removing existing details. P4 then adjusts the artwork by fine-tuning the lighting and balancing the visual weight between both sides.}
  \label{fig:P4}
\end{figure*}

\paragraph{Narrowing the Configuration into a Scoped Agenda}
One use was to break an overwhelming revision space into a set of manageable steps. 
While P4 described the baseline system as making her feel that everything about her artwork needed tweaking and that the revision might never finish, she mentioned: 
``\textit{Context cards give me a sense that I can revise step by step.}'' After asking the system ``\textit{whether anything about my artwork was necessary to change}'' and receiving two directions for the two main dragon characters, she dropped almost all of her active cards, and kept two cards corresponding to those suggestions, letting the card set act as a scoped agenda. Subsequent iterations focused on the two dragons, with new cards added against each (Fig.~\ref{fig:P4}). 

Similarly, P7 narrowed his context card set by creative stage. When he worked on the environment rough, his cards were named ``worldview regional map draft''; he then added a ``worldview functional facility design draft'' as he moved into object design, keeping the feedback aligned with the stage of the work.

\paragraph{Negative Cards as Guardrails}

\begin{figure*}[ht]
  \centering
  \includegraphics[width=\textwidth]{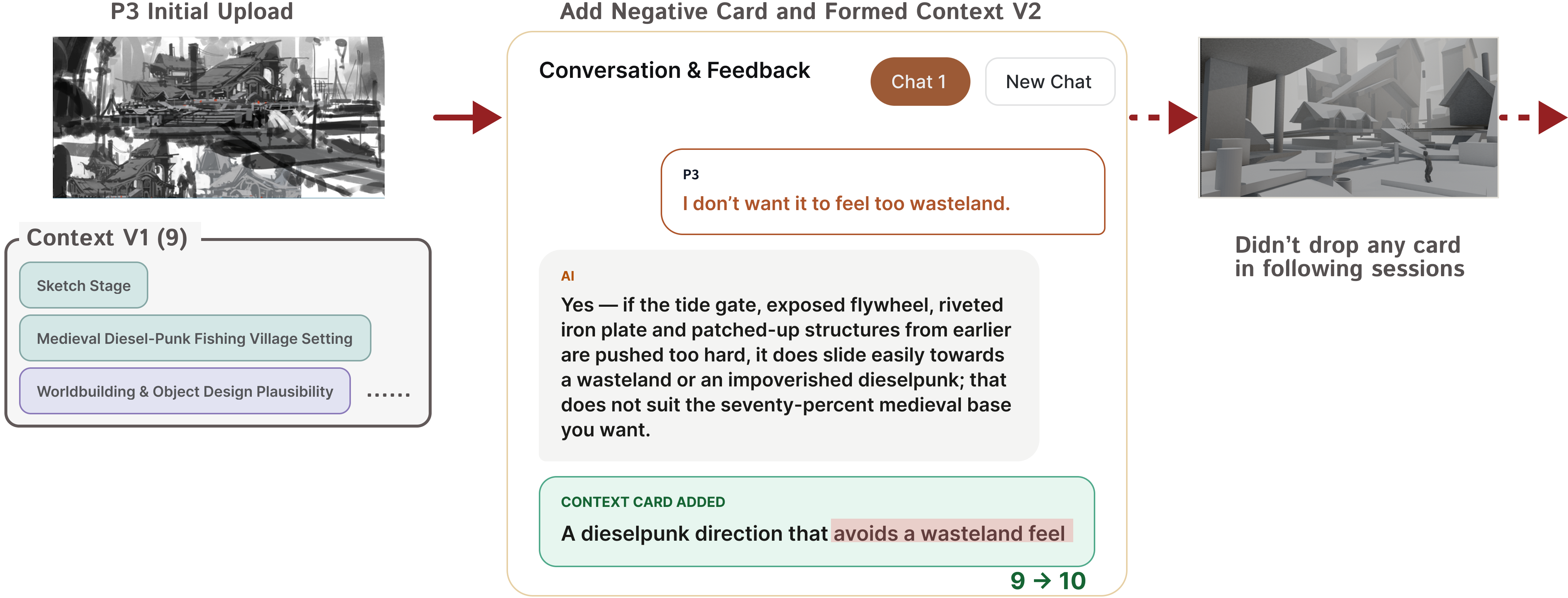}
  \caption{
  P3's example of using a negative context card as a guardrail when interacting with the Context Card Prototype.
  }
  \Description{The figure illustrates P3's use of a negative context card as a guardrail. P3 initially uploads a sketch-stage environment and has nine context cards selected, including a medieval diesel-punk fishing village setting and worldbuilding and object-design plausibility. During the conversation, P3 expresses that they do not want the design to feel too wasteland-like. The AI identifies this concern and adds a context card specifying a diesel-punk direction that avoids a wasteland feel, increasing the context configuration from nine to ten cards. The figure notes that P3 did not remove any cards in subsequent sessions.}
  \label{fig:P3}
\end{figure*}

The opposite move was to add cards that constrained the feedback. Across five sessions, P3's context cards set only ever grew (Fig.~\ref{fig:P3}). He added cards to exclude directions. For instance, adding ``a dieselpunk direction that avoids a wasteland feel,'' context card ``\textit{made the whole project stay focused on this medieval kind of architecture and stopped drifting towards a wasteland.''} 
P5 encoded her weakness (\textit{``not good at perspective view''}) into a context card to avoid feedback being overly focused on evaluating the accuracy of perspective view, showing that context can also allow the artist to delimit the criteria by which the work was judged.

\subsubsection{From Card to Feedback to Next Move}
\label{sec:loop}
Artists' responses to a feedback led back to the context cards in three ways, which we follow as loops. In the first two, the artist stayed on the same artwork and responded by changing the cards, either directly in the card panel or through discussion in chat. In the third loop, the artist responded by revising the artwork and carried the cards into the next session. The full interaction can be found in Appendix~\ref{Appendix_Participant_Loop}.

\paragraph{card → feedback → card-panel edit → next feedback}

By isolating consecutive feedback requests on the same artwork with context changes but no intervening chat, this loop provides the most direct evidence of how context revisions shaped subsequent feedback.
Nine artists closed this loop 22 times, 16 of them by adding a card about the artwork. The added card set the main advice of the next feedback in 9 of these 16, and was cited while the main advice came from other cards in 5.

P7's cards for a 3D sketch of a wasteland settlement described a patchwork aesthetic and a reviewer who weighs ``structure and use''. Drawing on these cards, the feedback suggested ``\textit{adjusting the surrounding layout}''. P7 recalled in the interview that ``\textit{I was still asking about the earlier things}'', so he imported the card ``currently at the 3D sketch stage'', which stated that he wanted to clarify ``\textit{the overall scale}'' from his library history. The next feedback cited this card and moved from layout to scale, noting that ``scale evidence is concentrated in the lower half of the frame.''


\paragraph{card → feedback → chat → new card → next feedback}

In this loop the artist answers a feedback in chat, either taking up its reading or correcting it, and the system turns the message into a suggested card. In the 29 cases followed by another feedback item on the same artwork, that item cited the new card 23 times.

In P8's artwork of a ruins scene, a feedback citing the card ``\textit{myth instead of a European label}'' read the myth as a structural force (``\textit{make the world tree a structure, not added decoration}''). This reading gave P8 a new idea; P8 proposed in the chat to replace a triangular column with a world tree and saved the suggested card ``\textit{the world tree as the central compositional core.}'' The next feedback cited the new card and noted that "the tree's reach must go beyond the original column's footprint." 

When a feedback took P2's card ``\textit{dieselpunk and interwar military-industrial aesthetics}'' as the robot's actual technology, P2 replied that the armor ``\textit{is driven by magic}'' and saved the card ``\textit{dieselpunk only as visual vocabulary, core power from magic.}'' The next feedback then proposed to ``\textit{protect the magic core with the existing armor vocabulary, with no need to add any combustion-engine parts.}'' Correcting the AI in chat was not itself new, since 7 of the 11 artists already did so in Week 1. The next feedback drew on both the chat reply and the new card. A later session, however, received only the chat of the session it continued, so a correction outlasted its session only once it was saved as a card.



\paragraph{card → feedback → revised artwork with carried cards → new feedback}

This loop includes a change in the artwork, and it was taken by 9 artists who continued an artwork across sessions. P5 sketched a character who has just come up out of the water, and initially mentioned in a context card that she planned to ``\textit{cover the lower body with a simple water surface}''. The feedback took up this plan but advised her to draw ``a more continuous water line'' across the lower torso. In the interview, P5 said the feedback made her feel she ``\textit{could go on to finish the lower body}''. P5 revised the sketch by adding the lower body and added the card ``\textit{perspective and proportions from the waist to the thigh}''. The next feedback cited the cards and suggested sketching hip–knee–ankle lines under the water. 


\subsection{RQ2 Findings: Reassessing Intentions, from the Artwork to Creative Practice}
\label{sec:findings-rq2}

Context cards, however, did not only work outward on the feedback artists received. Artists also turned them inward, using the materialized context to reassess  their creative intentions at two levels. Closest in, reassessment stayed with  the current artwork. New insights from single exchanges gave artists fresh grounds for reassessing their intentions, while the context card set, which persisted across sessions, gave artists a way to organize and return to their existing thinking. Further out, this reassessment reached beyond a single artwork, prompting artists to reflect on their broader creative process.

\subsubsection{Insight Across the Arc of Context-Informed Interaction}
\label{sec:insight}
At the closest reach, new insights surfaced at successive points along the interaction, from the first onboarding questions to the context cards themselves, and to the back-and-forth of discussion.

\paragraph{Contextual Onboarding} When P1 was asked to state his intentions during the onboarding, he recalled ``\textit{the system suddenly asked what feeling I hoped this image would give viewers,}'' and looking at the piece, he realized he ``\textit{didn't have any very deep thoughts about it.}'' The question turned his attention to ``\textit{thinking more about what the viewer is actually going to see.}'' He subsequently stated his goal of wanting the image to feel more lively during the interaction, and he liked the system's responding feedback on placing each character at a different point in a sequence of actions.

\begin{figure*}[ht]
  \centering
  \includegraphics[width=\textwidth]{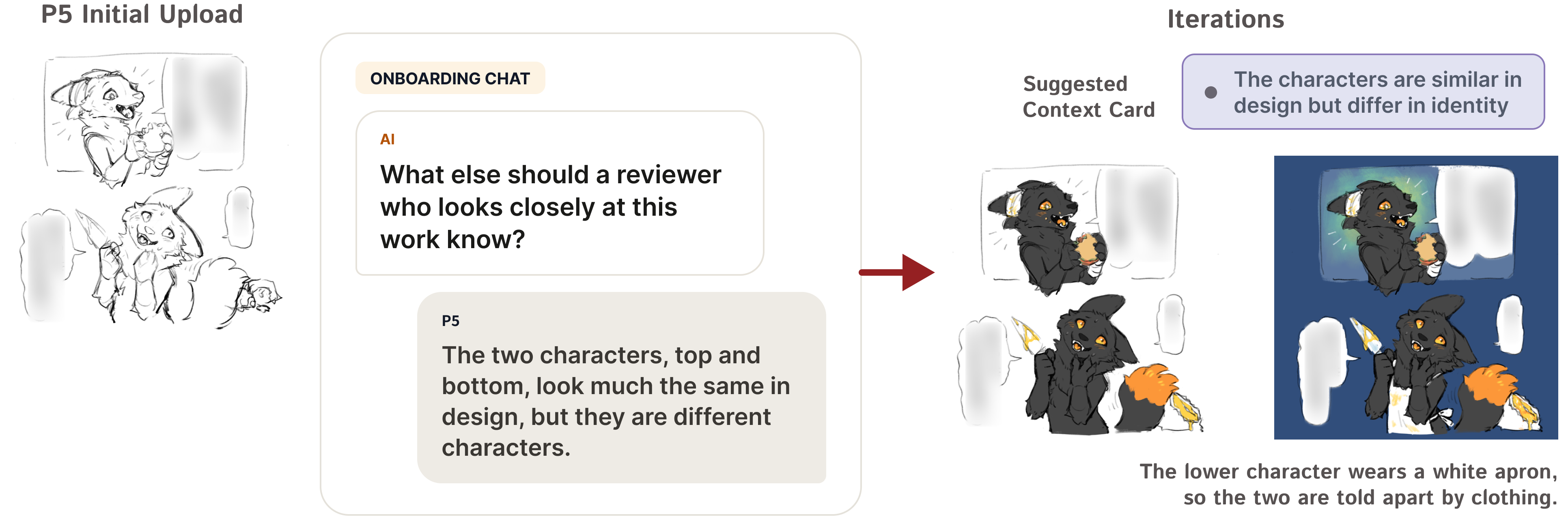}
  \caption{
  P5's example of gaining insight through context card interaction.
  }
  \Description{The figure illustrates P5's example of gaining insight through context card interaction. P5 initially uploads a drawing showing two similar-looking characters. During an onboarding chat, the AI asks what a close reviewer should know about the work, and P5 explains that the two characters look similar in design but have different identities. The AI then suggests a context card stating that the characters are similar in design but differ in identity. In a subsequent iteration, the lower character is given a white apron, helping visually distinguish the two characters through clothing.}
  \label{fig:P5}
\end{figure*}

\paragraph{Context Cards} AI-suggested cards also produced new insights by putting into view angles the artist had not thought to consider. For P9, the suggested cards opened ``\textit{a new perspective for the discussion of the work that I hadn't known before.}'' Across six projects, she saved 25 of the 36 cards the system suggested. For P5, a context card converted a passing remark into a defined problem (Fig.~\ref{fig:P5}). She had told the system that her two characters looked alike but were different characters, and the system turned this note into the card ``\textit{the characters are similar in design but differ in identity.}'' That context card helped with her later discussion, as she raised the concern that readers might not tell the two characters apart in the chat and took the system's suggestion to distinguish the two through clothing.

\paragraph{Feedback and Discussion} Insight also emerged later from the discussion itself, and in P4's case from resisting it. Within a session, P4 entered one exchange to talk the system into a stage-lighting approach she had already settled on. When feedback kept pushing back, she made several context card adjustments and landed on the idea of relocating the story to a stage; it was a direction she hadn't been looking for, but she preferred it. She explained, \textit{``We're clearly discussing one particular point, but at some moment it might suddenly spark other possibilities for this piece,''} adding that \textit{``if I were creating on my own I don't think I'd have that kind of idea.''} 

Artists also read part of the feedback as the conventions of their practice and used it to learn them. Experienced artists (P1, P6, P10, P11) took such suggestions as reminders of principles they already knew but overlooked. As P10 put it in the interview, the suggestions were ``\textit{all the big principles of drawing that everyone sometimes misses, so it is like being reminded of them again.}'' 

However, because the context card system could spark new insight at every stage, some artists felt drawn into a state of endless revision. P4, for instance, had to remind herself that \textit{``creating and getting feedback from AI needs a balance,''} and deliberately set a point to stop seeking feedback and return to making the artwork.

\subsubsection{Context Cards as Cognitive Artifacts}
Apart from surfacing new insight, context cards functioned as cognitive artifacts, which are external representations of thoughts that help artists organize their thinking ~\cite{kirsh2010thinking}.

\paragraph{Articulating Loosely Formed Intentions}

Context cards took artists' thoughts that were internal or transient and gave them an external, inspectable, persistent form the artist could examine and return to. For P6, context cards often expressed the thoughts more precisely than she could unaided (\textit{``When I write it myself I may not put it precisely enough.''}). P6's acceptance rate for cards suggested by the system throughout the week of interaction was 88.3\%. 

Some participants offloaded more of the articulation from the start. For example, when asked in the first onboarding session whose perspective the feedback should take, P8 replied only that the image should be ``\textit{good-looking and logical, with a natural flow,}'' skipped the follow-up question, and switched on the system's suggested card ``\textit{character appeal and natural narrative reading}''. P8's diary described the card as the more precise angle he had wanted. He also recalled that extracting feedback from the baseline system \textit{``took more effort,''} because it required him to position their work more clearly upfront. 

\paragraph{Rechecking Where Their Thinking Stands}

Once artists' thoughts were externalized, context cards persisted across sessions and became a standing record that artists returned to for reassessing where their thinking currently stood. 

P4 treated the reused cards as a running reminder, \textit{``telling me which things this piece has been carrying along, and I can check if I still need them or not''}. When feedback suggested that the background and story could carry the characters' acting, she shifted her focus from expression to the story and removed the context card that prioritized expression to set the topic aside. 

Context cards also tracked thinking as it developed; P8 had already noticed in Week 1 which direction of style was leaning, and in the third of eight Week 2 sessions added the card  ``\textit{the influence on how characters are handled}'' naming the Japanese and Korean style influence rather than an intention set in advance.

\paragraph{Clearing the Mind Through Seeing the Subtraction}
The same externalization also worked through subtraction. Physically laying the context card set out and taking cards away gave artists a way to clear their minds.
Artists were able to turn an internal tangle into something they could see, arrange, and remove noise from. What mattered more was the act of watching it shrink.


P5 felt that context cards \textit{``take the key points out, and we can have discussion about those key points.''} She explained that with context cards laid out in front, her scattered thinking became something she could hold steady and work through.  \textit{``This actually helps me concentrate better on the particular points I want.''} 



\subsubsection{Reflecting on Creative Habits}
The two effects so far stayed with the artwork, but the interaction also prompted artists to reassess habits extending beyond the current artwork.

\paragraph{Creative Friction Encouraging Ongoing Reflection} 
The slower process P6 went through inserted a middle stage of \textit{``studying the composition and how to make it better.'' } P6 made 28 feedback requests on the same artwork over a week, and recalled that \textit{``it really was quite painful, but I still finished the artwork.''} Her diary noted that it seemed to make her ``\textit{more eager to discuss with the system and think things through.}'' In the interview she judged the finished piece \textit{``quite a breakthrough''} by reaching a level of completeness well beyond her usual impulsive drawings. 


Participants also described carrying this reflective pause into how they look at their work outside the system. P6 would mentally simulate the system’s suggestions when revising her other work, even imagining how different perspectives might respond to older pieces. P7 described the sessions as widening the range of possibilities he now expected to weigh: \textit{``in future when you create you'll think through more different layers, things you hadn't thought of before''} in his diaries.

\paragraph{Reconsidering an Established Pace.} 
The friction also prompted some artists to reconsider creative pace.
P4 described developing a tendency to pause rather than immediately committing to her first idea, recalling a discussion with the system about a house design \textit{``allows me to stop and ask myself, does it really look like this?''} in the interview.



\paragraph{Rethinking the Order of Steps} P3 concluded that he had been sequencing his work backward by starting with composition rather than layout. Recalling how he began his artwork on a medieval fishing village, he said he had been ``\textit{a bit agitated, so I just placed the blocks at random, hoping to find a better-looking composition by chance.}'' Over three days, four of seven feedbacks on this piece traced how the catch moved through the village and suggested first choosing ``\textit{a complete fishing work chain}''. He reported having learned that in the future he needs to put layout first, including characters' flow lines, and to think about composition alongside or later on. 



P10 similarly shifted from repeatedly revising a generated image to revising the prompt behind it, uploading 13 distinct images in the first week against three in the second, when he instead re-sent or extended the same request.

\section{Discussion}
\label{sec:Discussion}

\subsection{Contextual Practices Across Repeated Interactions}
We set out to understand how professional illustrators and concept artists build and revise the context behind AI feedback across an ongoing creative process, and how that interaction shapes their thinking. Some insights arose within a single exchange: onboarding, one card, or one discussion. Other practices required repeated use: returning to carried cards to reassess where their thinking stood, retiring concerns as stages closed, and continuing one artwork over several days. These are the practices that single-session evaluations of creativity-support tools cannot capture~\cite{liu2026artkrit, long2024not}. 
Beyond immediate responses to feedback, our deployment revealed how artists progressively adapted their contextual practices and, in some cases, reconsidered broader creative habits. However, participants' reflections on future practice are reported intentions, and whether these practices last in their creative routines remains open.

\subsection{Negotiating the Normative Ground of AI Feedback}
Generative AI can expand what an individual creator produces while making work across creators more similar~\cite{anderson2024homogenization, doshi2024generative}. Such convergence can carry particular cultural norms, as when AI suggestions shift writers toward Western styles~\cite{agarwal2025western} and may be reinforced through post-training preferences for familiar responses~\cite{zhang2026verbalized}. In Li et al.'s terms, AI feedback has a \emph{normative ground}: assumptions about what good work looks like that are built into the tool~\cite{li2023beyond, calderwood2025phraselette}. If these assumptions stay implicit, feedback may push artists toward dominant conventions even when they intend something else.

Yet these normative tendencies can also become resources for artists, not only constraints on creative expression. Artists used context cards to work with conventions in two ways. First, they examined conventional knowledge, as when experienced artists took suggestions as reminders of overlooked conventions of their art world~\cite{becker2008artworlds} (Sec.~\ref{sec:insight}) and P9 probed the model's understanding of two concepts (Sec.~\ref{sec:steer}). They also steered feedback away from conventional readings of a genre or cultural label (P2, P3 and P8, Sec.~\ref{sec:steer} and ~\ref{sec:loop}). In both cases, the cards made explicit whether an artist wanted to learn a convention or depart from it.


This suggests that negotiation can support artistic autonomy with AI feedback. It extends Kreminski's argument that preserving authorship requires systems to elicit and refine creators' own expressive intent~\cite{kreminski2024dearth}: participants articulated what mattered to them partly in response to how the model read their work, and in doing so stated where they departed from its defaults. The negotiation was uneven, however. Cards let artists control what the model was told, but offered only indirect control over how it interpreted that information, and AI-suggested cards could introduce normative assumptions. Artists countered unwanted readings with negative cards or repeated corrections, while the tendencies behind those readings stayed out of reach.


Future systems could give artists access to these tendencies directly, extending materialization from the context of feedback to the model's evaluative behavior. Artists' accumulated corrections could serve as editable training signals for adapting a feedback model~\cite{amershi2014power, fiebrink2018machine}. Work on interpretability and activation steering~\cite{chen2024designing, chen2025persona}, along with artistic practices that manipulate generative models' internal representations~\cite{broad2022network}, suggests ways to make some of these tendencies inspectable and adjustable. The aim would not be more agreeable feedback, since disagreement could prompt reflection, as when P4's repeated pushback on feedback led her to new idea (Sec.~\ref{sec:insight}). Instead, artists could help set the normative ground their work is judged against, choosing which conventions to learn from or resist and where the AI should push back. 


\subsection{Materialized Context as a Medium for Thought}
Beyond grounding AI feedback, context cards supported creative cognition both directly, as artists thought \textit{with} the cards themselves, and indirectly, \textit{through} the feedback the cards shaped. Materialized context thus became an \emph{object-to-think-with}~\cite{papert1980mindstorms}, assembled and recombined piece by piece in the manner of bricolage~\cite{vallgaarda2015interaction}, rather than merely an input the system consumed. As in work on external cognition, laying context out as discrete cards surfaced relationships that are hard to notice internally~\cite{scaife1996external}, and organizing and removing cards acted as \emph{epistemic actions}~\cite{kirsh1994distinguishing} that helped artists reassess their thinking as their focus shifted, leaving persistent, reusable \emph{epistemic artifacts}~\cite{tricaud_BL_epistemic_2024}.

Externalization alone, however, is what any notes would offer. Materialized context adds a reciprocal link between these epistemic activities and feedback configuration. Each critique offered a reading of artists' articulated intentions, and the distance between that reading and what artists meant became something to think with, as unexpected readings opened new directions and misreadings exposed what artists had left unsaid. Artists could fold these insights or corrections into revised cards that the next feedback drew on. While artists already corrected the AI in chat in Week 1, materialization allowed them to turn these corrections into persistent, revisable components of the contextual basis of future feedback (Sec.~\ref{sec:loop}). 


\subsection{Designing for Evolving Context and Creative Reflection}
\paragraph{Representing evolving intentions.}
As artists' thinking evolves through feedback, its contextual basis should evolve alongside it. Participants removed cards when concerns were resolved, their focus shifted, or they wished to set a topic aside. Future work could introduce explicit states such as \textit{open, protected, resolved, set aside}, and \textit{discarded} to distinguish these reasons while communicating what feedback should attend to or leave alone. In particular, a \textit{protected} state could operationalize negative constraints (P3, P5), allowing artists to preserve deliberate decisions without repeatedly defending them. Such states may be valuable across sustained interactions, although managing them introduces additional effort, and overly restrictive constraints may limit useful challenges to artists' assumptions.

\paragraph{Tracing the development of intentions.}
Creative practitioners revisit version histories to reflect on their process and growth~\cite{sterman2022towards}. Versioned context sets could similarly help artists revisit earlier framings and trace how their intentions evolved through feedback. Distinguishing artist-authored context, AI reformulations, and AI-suggested perspectives could further reveal how AI participated in shaping their thinking (P6, P8, P9). However, these histories contain potentially sensitive intentions and rejected directions, raising privacy and intellectual property concerns. They should remain private by default, with artists retaining control over their storage, export, deletion, and use in model adaptation.

\paragraph{Supporting closure.}
Because feedback generation favored previously unaddressed topics, successive requests tended to introduce new concerns, drawing some artists into endless revision. Much like infinite feeds that remove natural stopping cues~\cite{rixen2023loop}, AI feedback systems that continually offer new critiques leave artists to determine when to stop. P4 managed this by narrowing her context set to essential changes and setting a stopping point. Future tools could support closure by excluding resolved concerns from subsequent critique or indicating when no major issues remain within the active context. However, prolonged deliberation also introduced productive friction for P6, prompting reflection on compositional problems she would normally overlook, consistent with how design friction can encourage reflection~\cite{cox2016design}. Stopping support should therefore remain artist-directed, facilitating closure during refinement without prematurely limiting exploration.

\subsection{Limitations}
\label{sec:limitation}
Our two conditions followed a fixed sequence rather than being counterbalanced, so that we could observe how artists worked within a familiar setup before introducing materialized context. Second-week behavior may therefore not stem from the study system alone: what participants picked up in the first week, such as growing used to AI feedback, could carry over, and we cannot fully separate effects of time and practice from those of materializing context. Cross-condition comparisons thus describe differences, not causes. Participants' prior familiarity with GenAI also varied (Table~\ref{tab:demographics}), which may have shaped how readily they configured context.

The two-week deployment is a short window into creative practice. Only 12 of 42 artworks appeared at more than one stage, and some participants, constrained by ongoing work, revisited existing pieces rather than completing a full trajectory. Although these interactions still surfaced new insights, longer deployments could examine how context-management practices become embedded in everyday routines and whether they produce lasting changes in creative habits.

Our participants were professional digital illustrators and concept artists; artists in experimental or non-digital practices, who may not seek feedback in this way, are not represented. The onboarding questions, predefined context types, and AI-suggested cards may also have foregrounded some forms of context over others, and some intentions and visual intuitions resist verbal expression. Future systems could explore more open-ended scaffolding, including visual or artist-defined forms of context.

\begin{acks}
This work was partly supported by the National Science and Technology Council (NSTC), Taiwan (under NTSC 114-2221-E-002-218-MY3, and 114-2218-E-002-006), National Taiwan University (114L900902 and 115L8909) funded through the Ministry of Education (MOE), Taiwan; and by Google research grant. We also extend our gratitude to all participants and reviewers for their valuable feedback.
\end{acks}

\bibliographystyle{ACM-Reference-Format}

\bibliography{bibliography}

\lstset{
  basicstyle=\ttfamily,        
  breaklines=true,             
  escapeinside={(*@}{@*)},     
  columns=fullflexible         
}

\appendix

\section{Appendix A: Week 1 Engagement}
\label{Appendix_Week1}
\begin{table}[!ht]\caption{Week~1 engagement per participant with the baseline system. \emph{Sess.} counts all sessions, of which \emph{Cont.} were continuations that picked up a revised version of the previous session's artwork. \emph{Art.} counts distinct artworks that received at least one feedback item or AI chat reply. \emph{Fb.} counts structured feedback items received, and \emph{Chat} counts chat messages the artist sent after onboarding. P7, P9 and P10 requested no structured feedback in Week~1 and received feedback through chat only.}\label{tab:week1-engagement}
  \centering
  \footnotesize
  \setlength{\tabcolsep}{3pt}
  \begin{tabular*}{\columnwidth}{
    @{\extracolsep{\fill}}
    l
    r r
    r
    r r
    @{}
  }
    \toprule
    &
    \multicolumn{2}{c}{\textbf{Sessions}} &
    \multicolumn{1}{c}{\textbf{Artworks}} &
    \multicolumn{2}{c}{\textbf{Activity}} \\
    \cmidrule(lr){2-3}
    \cmidrule(lr){4-4}
    \cmidrule(l){5-6}
    \textbf{ID} &
    \textbf{Sess.} &
    \textbf{Cont.} &
    \textbf{Art.} &
    \textbf{Fb.} &
    \textbf{Chat} \\
    \midrule
    P1 & 9 & 4 & 3 & 38 & 23 \\
    P2 & 13 & 6 & 3 & 12 & 3 \\
    P3 & 13 & 6 & 2 & 22 & 20 \\
    P4 & 8 & 5 & 3 & 18 & 27 \\
    P5 & 14 & 6 & 6 & 29 & 6 \\
    P6 & 8 & 4 & 4 & 5 & 20 \\
    P7 & 12 & 5 & 7 & 0 & 51 \\
    P8 & 8 & 3 & 1 & 11 & 23 \\
    P9 & 19 & 7 & 11 & 0 & 72 \\
    P10 & 22 & 14 & 3 & 0 & 37 \\
    P11 & 47 & 6 & 6 & 61 & 57 \\
    \midrule
    Total & 173 & 66 & 49 & 196 & 339 \\
    \bottomrule
  \end{tabular*}

  \Description{A table with one row per participant, P1 to P11, and a total row. Columns report Week 1 sessions and continuations, artworks that received feedback, structured feedback items, and chat messages sent by the artist. Totals are 173 sessions, 66 continuations, 49 artworks, 196 feedback items, and 339 chat messages.}
\end{table}

\onecolumn
\section{Appendix B: Participants' Context Card Logs}
\label{Appendix_Participant_Context_Card}

\begin{figure}[!htp]
  \centering
  \includegraphics[width=\textwidth]{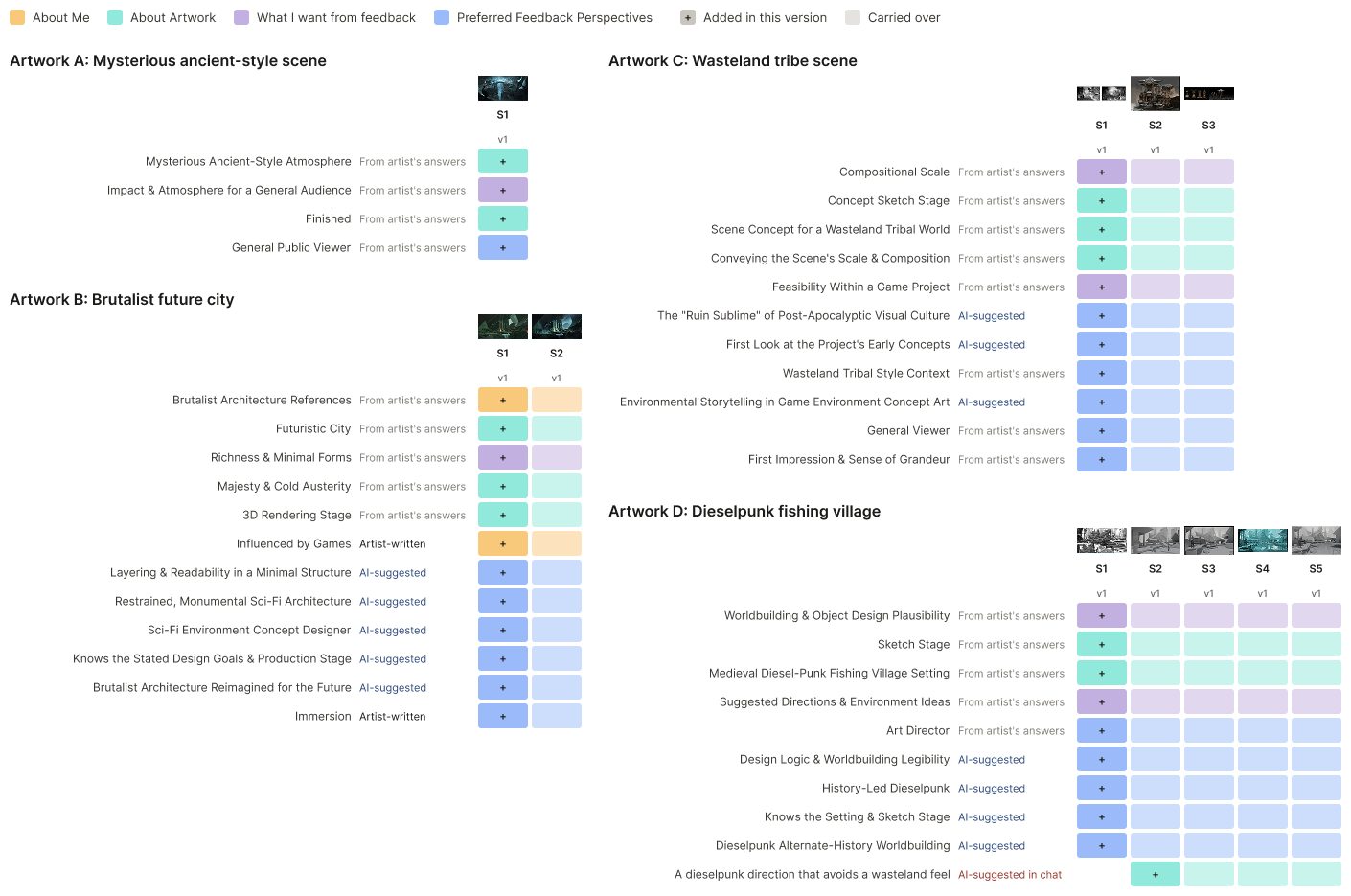}
  \caption{Context card log for P3 across four artworks (A--D). Each row is a context card, and the columns are artwork uploads at different stages of work (S1, S2, \ldots) and the context card versions (v1, v2, \ldots) that are confirmed after each modification.}
  \Description{Context card log for P3. A grid chart with four panels, one per artwork. Card titles are rows on the left with their origin, and thumbnails of each work-stage upload sit above columns, each with a single context card version. Coloured cells show when each card was active. A, the mysterious ancient-style scene, has one version with four cards, all from the artist's answers. B, the brutalist future city, has two stages; its twelve cards, including two the artist wrote, stay active in both. C, the wasteland tribe scene, has three stages with eleven cards carried over unchanged. D, the dieselpunk fishing village, has five stages; its nine starting cards persist, and one chat-suggested card is added at S2 and carried to S5.}
  \label{fig:p3cards}
\end{figure}

\begin{figure}[!htp]
  \centering
  \includegraphics[width=\textwidth]{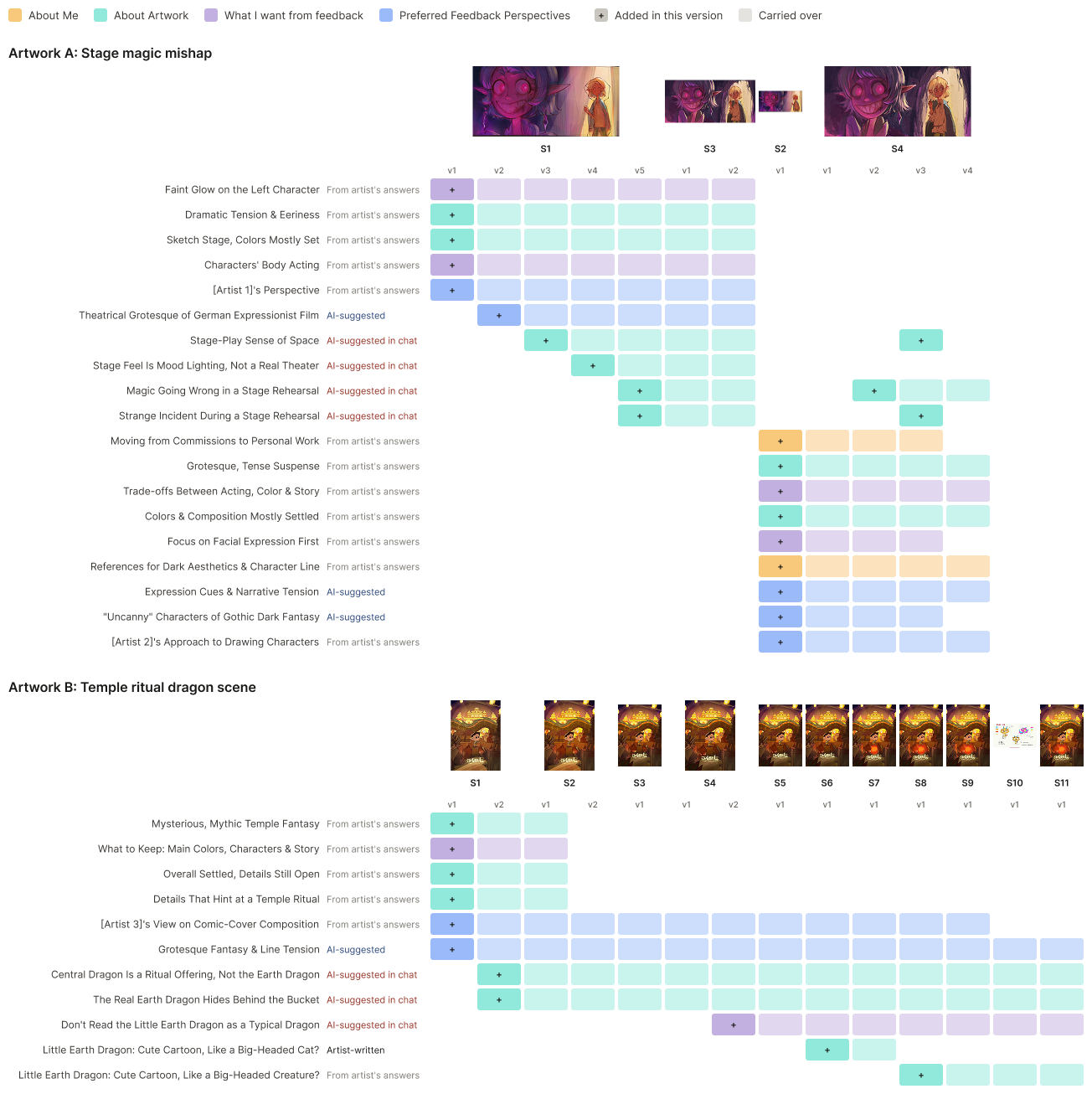}
  \caption{Context card log for P4 across two artworks (A--B). Each row is a context card, and the columns are artwork uploads at different stages of work (S1, S2, \ldots) and the context card versions (v1, v2, \ldots) that are confirmed after each modification.}
  \Description{Context card log for P4. A grid chart with two panels, one per artwork. Card titles are rows on the left with their origin, and thumbnails of each work-stage upload sit above columns of context card versions. Coloured cells show when each card was active. A, the stage magic mishap, has four stages and twelve versions. The first five cards are joined, one version at a time, by an AI-suggested external lens on theatrical grotesque and by chat-suggested cards on stage space, mood lighting, and magic going wrong in a rehearsal. These cards persist through S3. At S2 they all end, and a new set of nine cards begins, covering the move from commissions to personal work, grotesque suspense, facial expression, and dark aesthetics. Some of these are switched off by the last version of S4, while chat cards on the rehearsal mishap return in S4. B, the temple ritual dragon scene, has eleven stages and thirteen versions; S10 is a character sketch rather than the full scene. Four starting cards end after S2. Two external cards run through S9 or S11, and chat-suggested cards that read the central dragon as a ritual offering run through S11. A card the artist wrote about a cute, cat-like little dragon appears at S6 and S7 and is replaced from S8 by a similar card from the artist's answers.}
  \label{fig:p4cards}
\end{figure}

\begin{figure}[!htp]
  \centering
  \includegraphics[width=\textwidth]{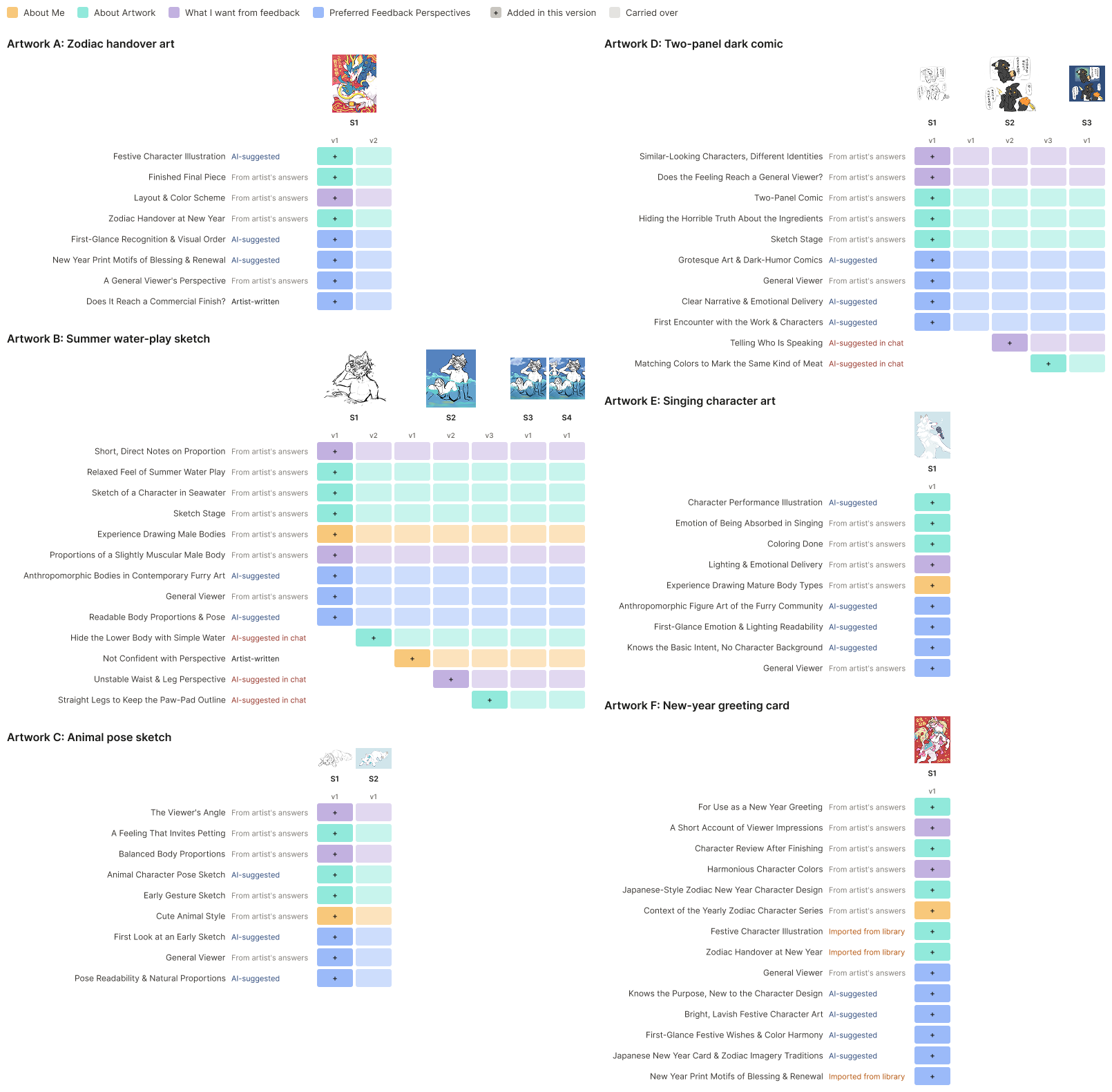}
  \caption{Context card log for P5 across six artworks (A--F). Each row is a context card, and the columns are artwork uploads at different stages of work (S1, S2, \ldots) and the context card versions (v1, v2, \ldots) that are confirmed after each modification.}
  \Description{Context card log for P5. A grid chart with six panels, one per artwork, labeled A to F. Card titles are rows on the left with their origin, and thumbnails of each work-stage upload sit above columns of context card versions. Coloured cells show when each card was active. A, the zodiac handover art, has one stage with two versions; all eight cards stay active in both. B, the summer water-play sketch, has four stages and seven versions. Its nine starting cards stay active throughout, and four cards are added later: three suggested in chat and one written by the artist, about hiding the lower body, perspective, waist and leg perspective, and straight legs. C, the animal pose sketch, has two stages with nine cards carried over unchanged. D, the two-panel dark comic, has three stages and five versions; its nine starting cards persist, and two chat-suggested cards are added during the second stage. E, the singing character art, has one version with nine cards. F, the new-year greeting card, has one version with fourteen cards, three of them imported from the library.}
  \label{fig:p5cards}
\end{figure}

\clearpage
\section{Appendix C: Participants' Context Interaction Loop Examples}
\label{Appendix_Participant_Loop}

\begin{figure}[!htp]
  \centering
  \includegraphics[width=\textwidth]{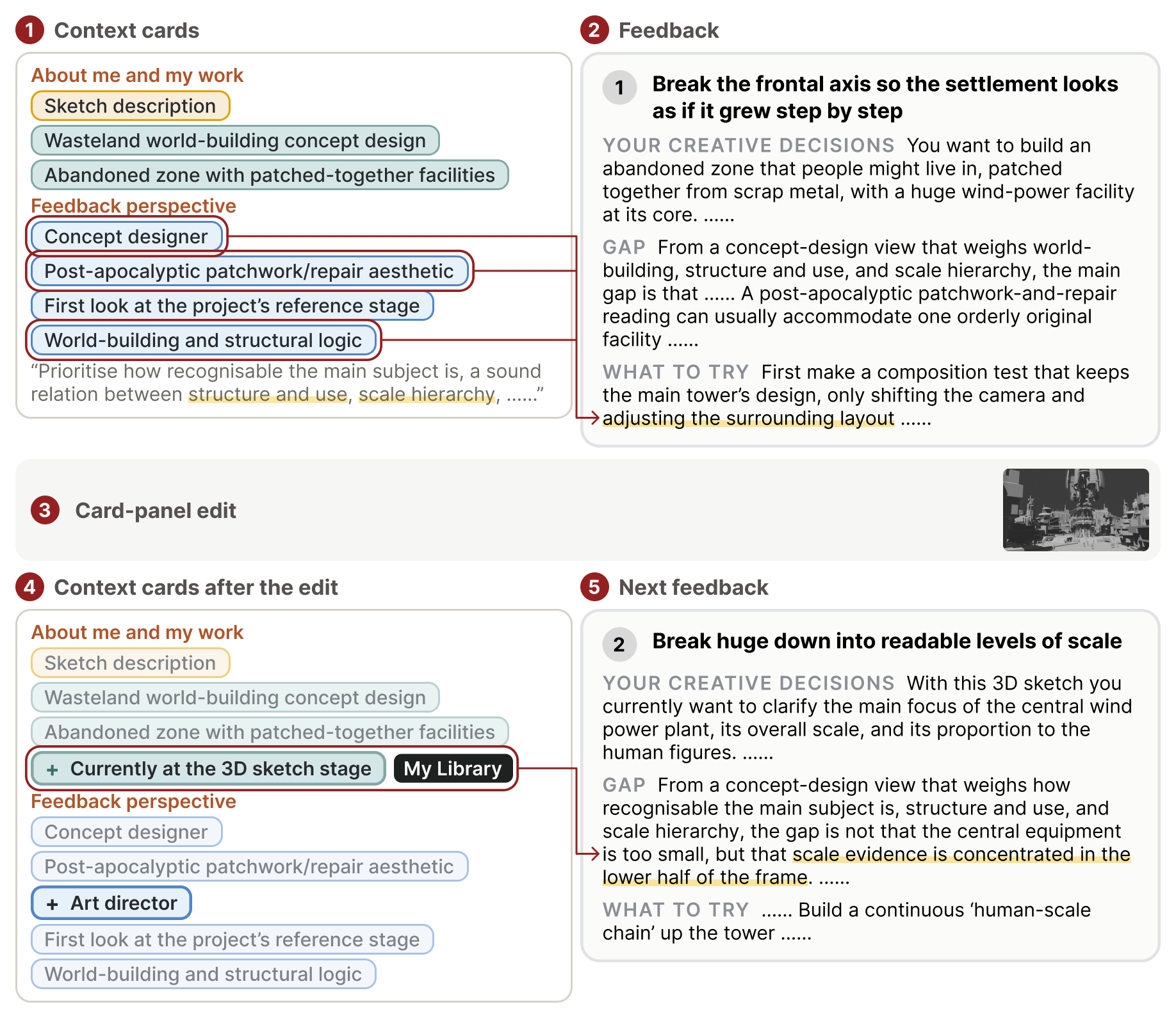}
  \caption{Interaction loop for P7 through a card-panel edit. Feedback draws on the active context cards (1--2). P7 then edits the card panel (3), adding a card from their library and an external card (4), and the next feedback reflects the new cards (5).}
  \Description{A five-part figure. Part 1 lists P7's context cards for a wasteland settlement concept, with three feedback-perspective cards outlined and linked by lines to the first feedback item in part 2. Part 3 shows a grey 3D sketch of the scene. Part 4 shows the cards after the edit, with two new cards, ``Currently at the 3D sketch stage'' from P7's library and ``Art director'', highlighted. A line links the new stage card to the second feedback item in part 5, which focuses on the 3D sketch and readable levels of scale.}
  \label{fig:loop_p7}
\end{figure}

\begin{figure}[!htp]
  \centering
  \includegraphics[width=\textwidth]{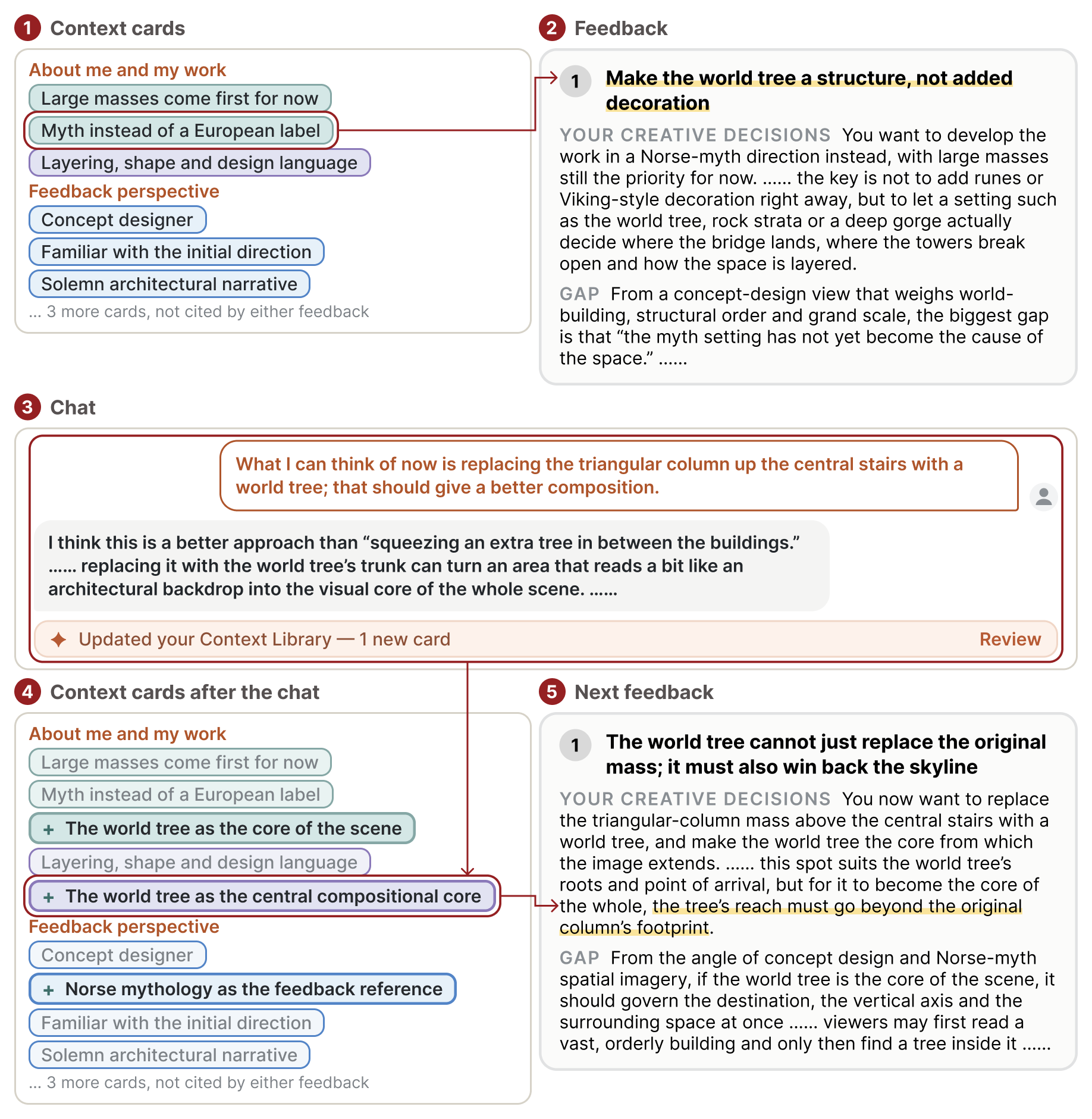}
  \caption{Interaction loop for P8 through chat. A context card shapes the first feedback (1--2). As P8 discusses a new idea in chat, the system suggests new cards (3), which P8 adds to the configuration (4) and which shape the next feedback (5).}
  \Description{A five-part figure. Part 1 lists P8's context cards for a ruins landscape, and a line links the card ``Myth instead of a European label'' to a feedback item in part 2 about making a world tree part of the structure. Part 3 shows a chat in which P8 proposes building the image around a world tree and replacing a central column with it; after each exchange, a notice reports one new card added to the context library. Part 4 shows the updated cards, with three new cards about the world tree as the core of the scene and Norse mythology as the feedback reference. A line links one new card to the next feedback item in part 5, which says the world tree must reach beyond the original column.}
  \label{fig:loop_p8}
\end{figure}

\begin{figure}[!htp]
  \centering
  \includegraphics[width=\textwidth]{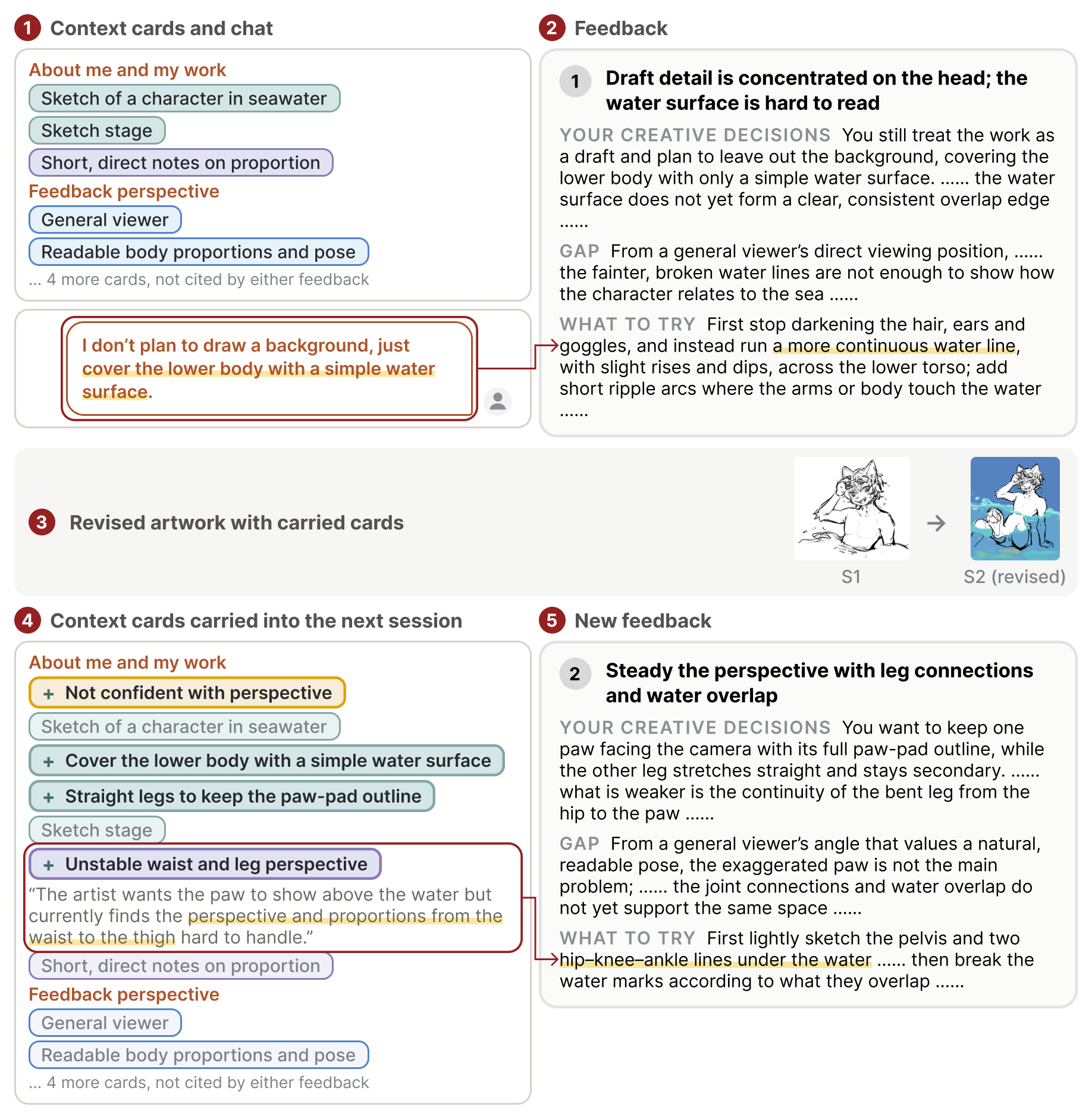}
  \caption{Interaction loop for P5 across an artwork revision. A chat message about P5's plan shapes the first feedback (1--2). P5 uploads a revised artwork (3), the existing cards are carried into the next session alongside newly added cards (4), and the next feedback builds on a new card (5).}
  \Description{A five-part figure. Part 1 lists P5's context cards and a chat message saying P5 will cover the character's lower body with a simple water surface; a line links this message to a feedback item in part 2 about making the water line easier to read. Part 3 shows the sketch at stage S1 and the coloured revision at S2. Part 4 shows the cards carried into the next session, with four new cards on perspective, the water surface, straight legs, and an unstable waist and leg perspective. A line links the waist and leg card to the next feedback item in part 5, which suggests sketching the hip, knee, and ankle lines under the water.}
  \label{fig:loop_p5}
\end{figure}

\end{document}